\pdfoutput=1
\documentclass[11pt]{article}
\usepackage[margin=0.90in]{geometry}
\usepackage[T1]{fontenc}
\usepackage{lmodern,microtype,amsmath,amssymb,amsthm,booktabs,multirow,graphicx,xcolor,enumitem}
\usepackage{fancyhdr}
\usepackage{hyperref}
\hypersetup{
  colorlinks=true,
  linkcolor=blue!40!black,
  urlcolor=blue!50!black,
  citecolor=blue!40!black,
  pdftitle={Joint Predictive Inference via Tabular Foundation Models Providing Only Marginal Predictions},
  pdfauthor={Zhaohui Li},
  pdfkeywords={copula processes, conformal prediction, joint predictive inference, tabular foundation models, TabICL, TabPFN}
}

\newtheorem{theorem}{Theorem}
\newtheorem{proposition}{Proposition}

\newcommand{\E}{\mathbb{E}}
\newcommand{\PP}{\mathbb{P}}
\newcommand{\R}{\mathbb{R}}
\newcommand{\ind}{\mathbf{1}}
\newcommand{\given}{\,\vert\,}
\newcommand{\diag}{\operatorname{diag}}
\newcommand{\tr}{\operatorname{tr}}
\newcommand{\Vol}{\operatorname{Vol}}
\newcommand{\DKL}{D_{\mathrm{KL}}}
\newcommand{\dTV}{d_{\mathrm{TV}}}

\setlist{nosep}
\title{Joint Predictive Inference via Tabular Foundation Models\\ Providing Only Marginal Predictions}
\author{Zhaohui Li\\[0.4em]
\small State Key Laboratory of Mathematical Sciences (SKLMS),\\
\small Academy of Mathematics and Systems Science,\\
\small Chinese Academy of Sciences, Beijing 100190, China}
\date{December 2026}

\begin{document}
\maketitle

\begin{abstract}
Tabular foundation models such as TabPFN and TabICL deliver strong univariate predictive distributions for continuous responses without task-specific training, yet many statistical applications require joint predictive inference across multiple inputs or output variables. Constructing a joint law solely by probing hypothetical context updates inherits the dependence biases of the pretrained prior and leaves marginal undercoverage uncorrected. We develop a training-free statistical plug-in framework combining a Schur-complement elliptical copula process (SCC-TFM) with two-level conformalized calibration (C-SCC). Dependence is learned directly from the observed context via profiled rank-normal marginal likelihood for spatial and functional queries, and via unit-grouped out-of-fold probability integral transforms for paired multi-output regression, with automatic selection across correlation kernels and Gaussian or Student-$t$ tails. We establish exact fixed-context Daniell--Kolmogorov consistency, characterize when conditional probing incurs prior-mismatch sign reversal or $O(n^{-1})$ attenuation, derive a three-term estimation bound and four-term total variation decomposition for composite copula estimation, and prove finite-sample coverage guarantees together with Kullback--Leibler volume optimality for conformal ellipsoids. Across 160 simulated process contexts, 120 multi-output datasets, heavy-tailed copula benchmarks, TabPFN~v2 cross-model checks, and two real tabular datasets, the procedure resolves oscillatory sign reversal and multi-output attenuation while delivering near-nominal coverage with narrower joint prediction regions.
\end{abstract}


\section{Introduction}\label{sec:intro}

Prior-data fitted networks (PFNs) and tabular foundation models (TFMs) learn an amortized predictive rule during pretraining on synthetic tasks and adapt to a new dataset through a single forward pass \cite{pfn,tab1,hollmann,tabicl,qu}. For continuous regression, a frozen model maps an observed context $D = \{(x_i, y_i)\}_{i=1}^n$ and a query input $x_\star$ to a full marginal predictive distribution, typically exposed through predictive quantiles or bin probabilities. This interface provides fast distributional regression on small and medium-sized tables without refitting neural weights.

Many uncertainty quantification tasks, however, depend on the joint distribution of several future responses rather than their separate margins. Examples include computing a prediction interval for an average response across unobserved locations, constructing a simultaneous band over a spatial region, evaluating the probability that two measurements of the same manufactured unit both satisfy tolerances, or conditioning on one newly observed outcome to update another. As Sklar's theorem makes clear, univariate predictive margins do not determine the joint distribution \cite{nelsen}. Standard scalar TFM objectives train pointwise marginal predictions, so multivariate dependence must be supplied or estimated by an additional statistical layer.

Several lines of work study joint uncertainty in modern predictive models. Classical Gaussian processes and copula processes induce coherent joint distributions across arbitrary query sets through positive-definite covariance kernels \cite{gpml,bonilla,wilson,demarta}. Neural processes and learned copula process heads train dedicated amortized decoders to emit structured joint densities \cite{cnp,markou,lowrank,gmcp,epicl}. Within the PFN literature, martingale-posterior approaches propagate predictive uncertainty to distributional functionals through forward resampling or surrogate copula updates \cite{hahn,mart,nagler,tabmgp,melnychuk}, while recent diagnostics document that sequential autoregressive queries of a frozen TFM can violate marginalization and ordering consistency \cite{agree}. In parallel, split conformal prediction provides distribution-free finite-sample coverage guarantees for univariate regression \cite{vovk,lei,romano}.

When deploying a frozen TFM in practice, retraining or modifying its architecture is often undesirable or infeasible. A natural plug-in alternative is to probe the frozen model by appending hypothetical responses $(x_i, y)$ to $D$ and measuring how predictions shift at another query $x_j$. While intuitive, this strategy relies entirely on whether the pretrained prior encodes the dependence pattern of the current dataset. Under oscillatory spatial dependence, a smooth pretraining prior can invert the correlation sign; under stacked multi-output rows, exchangeable attention attenuates single-row perturbations toward zero; and under raw TFM margins, intervals for aggregates such as a multi-site mean can suffer severe undercoverage even when the true correlation matrix is supplied.

This paper develops a training-free statistical plug-in framework that turns any frozen TFM marginal interface into a coherent, finite-sample calibrated joint predictive model. The framework pairs two components: a Schur-complement elliptical copula process (SCC-TFM) whose dependence kernel and tail parameter are estimated directly from the observed context $D$, and a two-level conformalized calibration layer (C-SCC) that recalibrates marginal probability integral transforms and constructs distribution-free joint prediction regions. The main contributions are as follows.

\begin{enumerate}
\item \textit{Data-adaptive plug-in joint modeling.} We construct a fixed-context elliptical copula process using exact Schur-complement conditional correlation matrices over a candidate library of radial, Mat\'ern, oscillatory, anisotropic, and multi-output coregionalization kernels with Gaussian or Student-$t$ tails. Dependence parameters are estimated from $D$ by profiled rank-normal marginal likelihood for process queries, with periodogram-seeded frequency search, and by unit-grouped out-of-fold composite copula likelihood for paired multi-output regression, with automatic BIC model selection.
\item \textit{Coherence and analysis of conditional probing.} We verify exact fixed-context Daniell--Kolmogorov consistency (Proposition~\ref{prop:kc}) and prove two structural limitations of probe-only dependence estimation: an irreducible prior-misspecification bias lower bound that implies sign reversal under opposing priors, and an $O(n^{-1})$ attenuation rate in stacked multi-output regression (Proposition~\ref{prop:probe}).
\item \textit{Estimation rates and finite-sample calibrated efficiency.} For composite copula estimation from out-of-fold probability integral transforms, we establish an explicit three-term parameter error bound separating block sampling error, marginal distortion, and tail trimming, together with an exact four-term total variation decomposition of the joint forecast (Theorem~\ref{thm:rate}). For C-SCC, we prove finite-sample coverage bounds in $[1-\alpha, 1-\alpha+(B+1)^{-1})$ for joint ellipsoids, simultaneous bands, and downstream functionals, and show that the true correlation matrix uniquely minimizes conformal ellipsoid volume via an exact Kullback--Leibler efficiency identity (Theorem~\ref{thm:conformal}).
\item \textit{Empirical validation across models and data.} Experiments on 160 simulated TabICLv2 gap contexts, 120 linear and nonlinear multi-output contexts, heavy-tailed Student-$t$ benchmarks, TabPFN~v2 cross-model transfers, and two real tabular datasets confirm the theoretical predictions and show consistent improvements in dependence accuracy, coverage, and region sharpness.
\end{enumerate}

Section~\ref{sec:setup} formalizes the statistical problem and coherence criteria. Section~\ref{sec:method} presents SCC-TFM and C-SCC. Section~\ref{sec:theory} states the assumptions and theoretical results. Section~\ref{sec:experiments} reports theoretical verifications, simulation benchmarks, cross-model transfers, and real-data applications. Section~\ref{sec:discussion} concludes with a brief discussion of scope and extensions. All proofs appear in Appendix~\ref{app:proofs}.

\section{Problem Formulation and Statistical Coherence}\label{sec:setup}

Let $\mathcal{X} \subseteq \R^p$ denote the input space and $\mathcal{A}$ a finite set of output labels. To treat multi-location and multi-output prediction uniformly, define the augmented index space $\mathcal{S} = \mathcal{X} \times \mathcal{A}$ and represent the response process as $W(s) = Y_a(x)$ for $s = (x, a) \in \mathcal{S}$. Single-output regression corresponds to $|\mathcal{A}| = 1$, where we write $s = x$ for brevity; paired multi-output regression pairs $(x, 0)$ and $(x, 1)$ at a shared unit covariate $x$. Independent replicate observations at the same covariate carry distinct unit identifiers so that observation noise is never conflated with querying the same random variable twice.

Given an observed context $D = \{(s_i, y_i)\}_{i=1}^n$ and any finite query tuple $S = (s_1, \ldots, s_m)$ of distinct indices in $\mathcal{S}$, our inferential target is the joint predictive distribution of the future noisy response vector $Y_S = (W(s_1), \ldots, W(s_m))^\top$ conditional on $D$, denoted $Q^*_{D,S}$. We emphasize that $Q^*_{D,S}$ describes observable future responses, including observation noise, rather than a noiseless latent regression function.

A frozen TFM provides a scalar predictive rule mapping any context $C$ and single query index $s$ to a marginal cumulative distribution function $\widehat{F}_{C,s}$ and corresponding quantile function $\widehat{Q}_{C,s} = \widehat{F}_{C,s}^{-1}$. In practice, TabICLv2 and TabPFN~v2 return predictive quantiles on a dense interior probability grid, which we extend to a continuous strictly increasing numerical distribution by monotone interpolation with bounded linear tails. Importantly, queries are evaluated independently against the fixed context $C$ so that $\widehat{F}_{C,s}$ never depends on what other queries appear in the same batch.

We require a plug-in predictive layer $(D, S) \mapsto \widehat{Q}_{D,S}$ to satisfy three statistical properties. First, for a fixed context $D$, the family $\{\widehat{Q}_{D,S}\}$ should be \emph{Kolmogorov consistent}: each coordinate marginal matches its specified TFM margin, reordering the query tuple permutes the joint law identically, and integrating out $S \setminus A$ from $\widehat{Q}_{D,S}$ recovers $\widehat{Q}_{D,A}$ for every subset $A \subseteq S$. Second, the dependence structure should be \emph{data-adaptive}: it should recover positive, negative, negligible, cross-output, and heavy-tailed dependence from $D$ even when the pretrained prior disagrees with the task at hand. Third, prediction regions derived from $\widehat{Q}_{D,S}$ should enjoy \emph{finite-sample coverage validity}: for a target level $1-\alpha$, joint ellipsoids, simultaneous bands, and intervals for downstream functionals $g(Y_S)$ should achieve valid coverage without assuming parametric correctness of the TFM margins.

\section{Methodology: SCC-TFM and C-SCC}\label{sec:method}

\subsection{Schur-complement elliptical copula process}\label{sec:scc_model}

Fix a context $D$ with observed index set $X_C = (s_1, \ldots, s_n)$. Let $K_\eta : \mathcal{S} \times \mathcal{S} \to \R$ be a positive-definite signal covariance function with unit marginal signal variance, $K_\eta(s, s) = 1$, parameterized by $\eta \in \mathcal{H}$, and let $\tau^2 > 0$ be a relative nugget parameter representing the ratio of idiosyncratic observation noise to signal variance. Including $\tau^2$ in the latent covariance accounts for observation noise at every query index and ensures strict positive definiteness.

Conditioning a zero-mean latent process with covariance $K_\eta(\cdot, \cdot) + \tau^2 \delta_{\cdot,\cdot}$ on observations at $X_C$ induces the Schur-complement posterior covariance matrix on any finite query set $S = (s_1, \ldots, s_m)$:
\begin{equation}\label{eq:schur_cov}
  \Sigma_\eta(S \given X_C)
  = K_\eta(S, S) - K_\eta(S, X_C)\bigl\{K_\eta(X_C, X_C) + \tau^2 I_n\bigr\}^{-1} K_\eta(X_C, S) + \tau^2 I_m.
\end{equation}
Normalizing $\Sigma_\eta(S \given X_C)$ to unit diagonal gives the conditional latent correlation matrix
\begin{equation}\label{eq:schur_corr}
  R_\eta(S \given X_C)
  = \diag\bigl\{\Sigma_\eta(S \given X_C)\bigr\}^{-1/2}\,
    \Sigma_\eta(S \given X_C)\,
    \diag\bigl\{\Sigma_\eta(S \given X_C)\bigr\}^{-1/2}.
\end{equation}
Note that an overall covariance scale factor $\sigma_f^2 > 0$ cancels identically in \eqref{eq:schur_corr}, so only the kernel hyperparameters and the noise-to-signal ratio $\tau^2$ enter the copula. Moreover, because the Schur complement depends on $S$ solely through pairwise kernel evaluations against $X_C$ and within $S$, any principal submatrix of $R_\eta(S \given X_C)$ equals $R_\eta(A \given X_C)$ for $A \subseteq S$.

To accommodate both light-tailed and heavy-tailed joint behavior, we couple the marginal predictive distributions through a centered elliptical copula \cite{demarta}. Let $\mathcal{E}_m(0, R, \nu_D)$ denote either the multivariate normal distribution $\mathcal{N}_m(0, R)$ when $\nu_D = \infty$ or the multivariate Student-$t$ distribution with $\nu_D \in (2, \infty)$ degrees of freedom and dispersion matrix $R$, and let $G_{\nu_D}$ denote its univariate marginal CDF. Importantly, $\nu_D$ depends only on the context $D$ and never on the query set $S$. The SCC-TFM joint predictive distribution $\widehat{Q}_{D,S}$ is defined generatively by
\begin{equation}\label{eq:elliptical_joint}
  Z_S \sim \mathcal{E}_m\bigl(0,\, R_{\hat\eta}(S \given X_C),\, \nu_D\bigr),
  \qquad
  Y_j = \widehat{F}_{D, s_j}^{-1}\bigl\{G_{\nu_D}(Z_j)\bigr\},
  \quad j = 1, \ldots, m.
\end{equation}
By construction, sampling from $\widehat{Q}_{D,S}$ requires one $m \times m$ Cholesky factorization, and conditioning on an observed subset $O \subset S$ reduces to closed-form Gaussian or Student-$t$ block conditioning on the transformed scores $z_O = G_{\nu_D}^{-1}\{\widehat{F}_{D,O}(y_O)\}$ followed by the marginal quantile maps.

Our candidate kernel library spans five single-output forms and one multi-output form, all standardized by the context feature standard deviations:
\begin{itemize}
\item \textit{Independence} (\texttt{ind}): $K_\eta(x, x') = 0$, yielding $R_\eta = I_m$.
\item \textit{Squared exponential} (\texttt{rbf}): $K_\eta(x, x') = \exp\{-\|x - x'\|_2^2 / (2\ell^2)\}$.
\item \textit{Mat\'ern-3/2} (\texttt{matern32}): $K_\eta(x, x') = (1 + \sqrt{3}\|x - x'\|_2 / \ell)\exp(-\sqrt{3}\|x - x'\|_2 / \ell)$.
\item \textit{Damped cosine} (\texttt{oscillatory}, for $p=1$): $K_\eta(x, x') = \exp\{-(x - x')^2 / (2\ell^2)\}\cos\{\omega(x - x')\}$.
\item \textit{Automatic relevance determination} (\texttt{ard\_rbf}, for $p>1$): $K_\eta(x, x') = \exp\{-\frac{1}{2}\sum_{d=1}^p (x_d - x'_d)^2 / \ell_d^2\}$.
\item \textit{Intrinsic coregionalization} (\texttt{multioutput\_icm}): for $s = (x, a)$ and $s' = (x', b)$,
\[
  K_\eta(s, s') = \exp\bigl\{-\|x - x'\|_2^2 / (2\ell_x^2)\bigr\}\,[R_f]_{ab} + \tau^2 [R_\varepsilon]_{ab}\,\ind\{x = x'\},
\]
where $R_f$ and $R_\varepsilon$ are positive-definite $q \times q$ correlation matrices parameterized via lower-triangular Cholesky factors, capturing both smooth cross-input sharing and within-unit correlated noise.
\end{itemize}

\subsection{Data-adaptive dependence estimation and model selection}\label{sec:estimation}

Estimating $\eta$ directly from $D$ avoids relying on hypothetical TFM updates that may reflect a mismatched pretraining prior. Two distinct data geometries arise in practice, and SCC-TFM handles both within the same Schur-complement family.

\paragraph{Mode A: Profiled rank-normal marginal likelihood for spatial and process queries.}
When the goal is to recover spatial or functional dependence across unobserved locations from a modest context $D$, partitioning $D$ into small local blocks can yield blocks shorter than an oscillation half-period and expose dependence estimation to local out-of-fold marginal overconfidence. Mode~A models the observed process on the rank-normal scale as a zero-mean stationary Gaussian copula process \cite{wilson}, so that the resulting Schur-complement correlation matches the exact latent posterior correlation for stationary or monotonically warped processes without strong deterministic trends. We compute rank-normal scores
\[
  z_i = \Phi^{-1}\!\left(\frac{\mathrm{rank}(y_i) - 0.5}{n}\right),
  \qquad i = 1, \ldots, n.
\]
The rank transformation is invariant to any strictly increasing marginal warping $y \mapsto g(y)$, separating latent spatial dependence from skewed response scales. Writing $C_\eta = K_\eta(X_C, X_C) + \tau^2 I_n$, the latent model $z \sim \mathcal{N}_n(0, \sigma_f^2 C_\eta)$ admits an exact closed-form profile maximizer for the global signal scale, $\hat\sigma_f^2(\eta) = z^\top C_\eta^{-1} z / n$, yielding the profiled negative log-likelihood
\begin{equation}\label{eq:gcp_mll}
  \mathcal{J}_{\mathrm{GCP}}(\eta)
  = \frac{1}{2}\Bigl[n\bigl\{\log(2\pi) + 1 + \log \hat\sigma_f^2(\eta)\bigr\} + \log|C_\eta|\Bigr].
\end{equation}
Because \eqref{eq:gcp_mll} incorporates all $\binom{n}{2}$ pairwise distances in $D$, it cleanly resolves global lengthscales and high-frequency sign changes. For the oscillatory kernel, we prevent local-minimum trapping at $\omega = 0$ by seeding bounded L-BFGS-B optimization at the top spectral peaks of a Lomb--Scargle periodogram evaluated on $(X_C, z)$ \cite{scargle}. Candidate kernels are then selected automatically by the Bayesian information criterion, $\mathrm{BIC} = 2\mathcal{J}_{\mathrm{GCP}}(\hat\eta) + k_{\mathrm{par}}\log n$, where $k_{\mathrm{par}}$ counts kernel parameters plus the profiled scale.

\paragraph{Mode B: Cross-fitted OOF-PIT composite copula MLE for multi-output and residual dependence.}
In paired multi-output regression or general tabular data with strong deterministic mean functions, ranking raw responses across $x$ conflates covariate-driven mean variation with residual dependence. Mode~B instead targets the TFM's predictive residual copula directly. We partition $D$ into $B$ disjoint holdout blocks $S_1, \ldots, S_B$: unit-grouped folds keeping all outputs of a given unit in the same block for multi-output data, or contiguous / cluster blocks for tabular residuals. For each block $b$, we run the frozen TFM once on $D_{-b} = D \setminus S_b$ to obtain strictly out-of-fold probability integral transforms (PITs)
\[
  u_{b,j}^{\mathrm{oof}} = \widehat{F}_{D_{-b}, s_{b,j}}(y_{b,j}),
  \qquad j \in S_b,
\]
and winsorize them to $\tilde{u}_{b,j} = \mathrm{clip}(u_{b,j}^{\mathrm{oof}}, \delta_n, 1 - \delta_n)$ with $\delta_n = \{2(n+1)\}^{-1}$ to guard against numerical infinities in extreme tails. Conditioning on $D_{-b}$ strips away arbitrary nonlinear conditional means while preserving within-block residual dependence. We estimate $\eta$ and optionally $\nu \in \{3, 5, 9, 20, \infty\}$ by maximizing the composite block elliptical copula log-likelihood
\begin{equation}\label{eq:comp_mle}
  \widehat{\eta}_{\mathrm{CF}}
  = \arg\max_{\eta \in \mathcal{H}}
    \sum_{b=1}^B \log c_{R_\eta(S_b \given X_{D_{-b}}),\, \nu}\bigl(\tilde{u}^{(b)}\bigr),
\end{equation}
where $c_{R,\nu}(u) = f_{\mathcal{E}_m(0,R,\nu)}(z) / \prod_{j=1}^m f_{\mathcal{E}_1(0,1,\nu)}(z_j)$ with $z_j = G_\nu^{-1}(u_j)$. Model selection across candidate kernels and Gaussian versus Student-$t$ tails again uses composite BIC.

\subsection{Two-level conformalized copula calibration (C-SCC)}\label{sec:cscc}

Accurate dependence alone cannot fix marginal undercoverage: if raw TFM predictive intervals are too narrow, even combining them with the exact true correlation matrix yields undercovered joint regions. C-SCC adds a lightweight two-level calibration layer using the same $B$ out-of-fold blocks $\{S_b\}_{b=1}^B$.

\paragraph{Level 1: Monotone marginal PIT recalibration.}
Given the pooled out-of-fold PITs $\{u_i^{\mathrm{oof}}\}_{i=1}^n$, we form a shrinkage-smoothed monotone empirical distribution function on a fine grid,
\[
  \widehat{G}_{\mathrm{cal}}(u) = (1 - \lambda)\widehat{F}_{\mathrm{emp}}(u) + \lambda u,
\]
with shrinkage $\lambda = 0.25$ to stabilize small-$n$ estimates while enforcing strict monotonicity. Recalibrated marginal CDFs and quantile functions follow immediately as $\widehat{F}_{\mathrm{cal}, s}(y) = \widehat{G}_{\mathrm{cal}}\{\widehat{F}_{D, s}(y)\}$ and $\widehat{F}_{\mathrm{cal}, s}^{-1}(v) = \widehat{F}_{D, s}^{-1}\{\widehat{G}_{\mathrm{cal}}^{-1}(v)\}$. Crucially, whenever block $b$ is scored during calibration below, $\widehat{G}_{\mathrm{cal}}^{(-b)}$ is fitted strictly leave-one-block-out using only $\bigcup_{j \neq b} S_j$ so that block exchangeability is preserved.

\paragraph{Level 2: Finite-sample conformal prediction regions.}
On each calibration block $b \in \{1, \ldots, B\}$, let $\tilde{z}_{S_b} = G_{\nu_D}^{-1}(\tilde{u}_{\mathrm{cal}}^{(b)})$ denote the recalibrated latent score vector and $R_b = R_{\hat\eta}(S_b \given X_{D_{-b}})$ the Schur-complement correlation matrix. We define three nonconformity scores covering multivariate and downstream targets:
\begin{align}
  s_{\mathrm{ell}}(b) &= \frac{1}{|S_b|}\,\tilde{z}_{S_b}^\top R_b^{-1} \tilde{z}_{S_b}, \label{eq:score_ell}\\
  s_{\sup}(b) &= \max_{j \in S_b} |\tilde{z}_{b,j}|, \label{eq:score_sup}\\
  s_g(b) &= \frac{|g(y_{S_b}) - \hat{m}_{g,b}|}{\hat{s}_{g,b}}, \label{eq:score_func}
\end{align}
where for any scalar functional $g : \R^{|S_b|} \to \R$ (such as the block average $\bar{Y} = |S_b|^{-1}\sum_{j \in S_b} Y_j$), $\hat{m}_{g,b}$ is the median and $\hat{s}_{g,b}$ is half the central 90\% width of $g(Y_{S_b})$ simulated from the fitted copula on block $b$. For a target miscoverage rate $\alpha \in (0, 1)$, let $\hat{q}_{1-\alpha}$ denote the $\lceil(1-\alpha)(B+1)\rceil$-th order statistic of the calibration scores $\{s_1, \ldots, s_B\}$ (with $\hat{q}_{1-\alpha} = +\infty$ if $\lceil(1-\alpha)(B+1)\rceil > B$). At a new query set $S_*$ of size $m$, C-SCC outputs:
\begin{itemize}
\item the \textit{conformal copula ellipsoid} $\widehat{\mathcal{C}}^{\mathrm{ell}}_{1-\alpha}(S_*) = \{y \in \R^m : m^{-1}\tilde{z}(y)^\top \widehat{R}_*^{-1} \tilde{z}(y) \le \hat{q}^{\mathrm{ell}}_{1-\alpha}\}$;
\item the \textit{conformal simultaneous band} $\widehat{\mathcal{C}}^{\mathrm{sim}}_{1-\alpha}(S_*) = \prod_{j=1}^m [\widehat{F}_{\mathrm{cal},j}^{-1}\{G_{\nu_D}(-\hat{q}^{\sup}_{1-\alpha})\},\, \widehat{F}_{\mathrm{cal},j}^{-1}\{G_{\nu_D}(\hat{q}^{\sup}_{1-\alpha})\}]$;
\item the \textit{conformal functional interval} $\widehat{\mathcal{C}}^g_{1-\alpha}(S_*) = [\hat{m}_{g,*} - \hat{q}^g_{1-\alpha}\hat{s}_{g,*},\; \hat{m}_{g,*} + \hat{q}^g_{1-\alpha}\hat{s}_{g,*}]$.
\end{itemize}
Evaluating the response-scale functional score \eqref{eq:score_func} guarantees valid finite-sample coverage for $g(Y_{S_*})$ even when responses are strongly skewed or nonlinearly transformed. Exact finite-sample exchangeability in Theorem~\ref{thm:conformal}(a) holds under split calibration, where $(\hat\eta, \widehat{G}_{\mathrm{cal}})$ are estimated on a training split disjoint from $B$ exchangeable calibration blocks of matching size $|S_b| = m$. When $n$ is very small, reusing $D$ via out-of-fold blocks provides a practical cross-validation approximation that avoids splitting away training observations; matching $|S_b| = m$ remains important for the dimension-dependent ellipsoid and simultaneous-band scores \eqref{eq:score_ell}--\eqref{eq:score_sup}.

\paragraph{Computational cost.}
SCC-TFM and C-SCC require $B$ out-of-fold forward passes of the frozen TFM (typically $B = 8$ to $10$), fewer calls than pairwise hypothetical probing ($mK = 20$ augmented contexts for $m=4$ anchors and $K=5$ levels). Evaluating the Schur complement costs $O(n^3)$ once per kernel evaluation during L-BFGS-B optimization, which takes well under a second for $n \le 200$, and joint sampling at test time costs $O(m^3)$.

\section{Theoretical Properties}\label{sec:theory}

We now formalize the assumptions and establish four theoretical results: fixed-context coherence, failure mechanisms of hypothetical-row probing, estimation and joint forecast error bounds for composite copula MLE, and finite-sample coverage with volume optimality for C-SCC.

\subsection{Assumptions}\label{sec:assumptions}

\begin{enumerate}[label=\textbf{(A\arabic*)},leftmargin=2.8em]
\item \textit{Continuous strictly increasing margins.} For every context $D$ and query index $s \in \mathcal{S}$, both the true conditional CDF $F^*_{D,s}$ and the estimated marginal CDF $\widehat{F}_{D,s}$ are continuous and strictly increasing on their common open interval support $\mathcal{Y}_s \subseteq \R$.
\item \textit{Target-set independence.} For a fixed context $D$, the marginal map $s \mapsto \widehat{F}_{D,s}$, the fitted kernel parameters $\hat\eta$, the context design $X_C$, and the tail parameter $\nu_D \in (2, \infty]$ depend only on $D$ and the individual index $s$, never on other indices in the query batch $S$.
\item \textit{Regularity of composite elliptical copula MLE.} The correlation model $\{R_\eta : \eta \in \mathcal{H}\}$ on a compact parameter space $\mathcal{H} \subset \R^q$ contains the true parameter $\eta^* \in \operatorname{int}(\mathcal{H})$. Across $B$ blocks $\{S_b\}_{b=1}^B$ of bounded size $m_b \le M$, the Gaussian copula block log-likelihood $\ell_b(\eta; u^{(b)}) = \log c_{R_\eta(S_b \given X_{D_{-b}})}(u^{(b)})$ satisfies: (i) strict identifiability, $\E[\ell_b(\eta; U^{(b)})] < \E[\ell_b(\eta^*; U^{(b)})]$ for all $\eta \neq \eta^*$; (ii) uniform local curvature, $\lambda_{\min}(-B^{-1}\sum_{b=1}^B \E[\nabla_\eta^2 \ell_b(\eta; U^{(b)})]) \ge \mu > 0$ on a ball $\mathcal{B}_r(\eta^*) \subseteq \mathcal{H}$; and (iii) uniform strict positive definiteness and bounded score sensitivity, $\lambda_{\min}(R_\eta(S_b \given X_{D_{-b}})) \ge \lambda_0 > 0$ and $\sup_{\eta \in \mathcal{H}, b} \|\nabla_\eta R_\eta(S_b \given X_{D_{-b}})\|_F \le L_R < \infty$.
\item \textit{Bounded marginal PIT error and tail trimming.} On each block $b$, the out-of-fold marginal CDF satisfies $\sup_{y \in \mathcal{Y}_s} |\widehat{F}_{D_{-b}, s}(y) - F^*_{D_{-b}, s}(y)| \le \varepsilon_F$, and PITs are winsorized to $[\delta_n, 1 - \delta_n]$ with $\delta_n \in (0, 1 - \Phi(1)]$.
\item \textit{Block exchangeability.} The $B$ calibration blocks and the test block share the same query size $|S_b| = m$, and their nonconformity scores $s_1, \ldots, s_B, s_{B+1}$ are exchangeable random variables with a continuous marginal distribution (no ties almost surely), as obtained under split calibration on exchangeable blocks.
\end{enumerate}

Assumption (A1) holds by construction for continuous strictly monotone interpolated quantiles. Assumption (A2) is enforced structurally by SCC-TFM whenever margins are evaluated point by point and $\hat\eta, \nu_D$ are fixed given $D$. Assumptions (A3)--(A4) are standard regularity conditions for semiparametric copula M-estimation with plug-in margins, and (A5) is the standard exchangeability condition of split conformal prediction applied at the block level.

\subsection{Coherence and limitations of conditional probing}\label{sec:theory_kc_probe}

\begin{proposition}[Fixed-context Daniell--Kolmogorov consistency]\label{prop:kc}
Fix a context $D$ and suppose (A1)--(A2) hold. Let $\{\widehat{Q}_{D,S}\}$ be the family of finite-dimensional distributions defined by \eqref{eq:schur_cov}--\eqref{eq:elliptical_joint} for any positive-definite kernel $K_{\hat\eta}$, relative nugget $\tau^2 > 0$, and context-only tail parameter $\nu_D \in (2, \infty]$. Then for every finite query tuple $S$, permutation $\pi$, and subset $A \subseteq S$:
\begin{enumerate}[label=(\roman*)]
\item $\widehat{Q}_{D,S}$ is a valid joint probability distribution with exact marginal preservation, $Y_j \sim \widehat{F}_{D,s_j}$ for all $j$;
\item $\widehat{Q}_{D, \pi(S)}$ equals the permuted law of $\widehat{Q}_{D,S}$;
\item integrating out $Y_{S \setminus A}$ from $\widehat{Q}_{D,S}$ recovers $\widehat{Q}_{D,A}$ identically.
\end{enumerate}
Consequently, $\{\widehat{Q}_{D,S}\}$ extends uniquely to a stochastic process on $\mathcal{S}$.
\end{proposition}

Proposition~\ref{prop:kc} ensures internal coherence across arbitrary query sets, including Student-$t$ tails provided $\nu_D$ does not vary with $|S|$. It also clarifies why target-set independence in (A2) is essential: any joint predictor whose pairwise correlation depends on other queries in the batch can remain positive definite and permutation equivariant while still violating marginalization consistency.

Before turning to the estimation guarantees of SCC-TFM, we formalize why relying solely on hypothetical-row probing of a frozen PFN fails systematically in two common regimes. Let $G_r(u, v) = \Phi[\{\Phi^{-1}(v) - r\Phi^{-1}(u)\} / \sqrt{1 - r^2}]$ denote the bivariate Gaussian copula conditional CDF at correlation $r \in (-1, 1)$, and let $\|f\|_\nu = (\sum_{k,l} \nu_{kl} f(u_k, v_l)^2)^{1/2}$ be the weighted $L^2$ norm on an interior probability grid containing at least one $u_k \neq 1/2$. Denote by $T^{\mathrm{PFN}}_{j\mid i}(t \given y)$ the updated CDF at $s_j$ returned after appending $(s_i, y)$ to $D$, and define the probe-projected correlation estimator
\[
  \hat{r}_{\mathrm{probe}}
  = \arg\min_{|r| \le r_{\max}} \|G_r - T^{\mathrm{PFN}}_{j\mid i}\|_\nu,
  \qquad r_{\max} \in (0, 1).
\]

\begin{proposition}[Prior-mismatch bias and multi-output attenuation of probing]\label{prop:probe}
Let $c_0 = \inf_{r, r' \in [-r_{\max}, r_{\max}],\, r \neq r'} \|G_r - G_{r'}\|_\nu / |r - r'| > 0$.
\begin{enumerate}[label=(\alph*)]
\item \textit{Prior-misspecification bias lower bound.} Suppose the true conditional copula surface is $G_{r^*}$, the Bayes-optimal predictor under the pretrained prior $\Pi_0$ has conditional surface $G_{r_0}$ with $r_0 \in [-r_{\max}, r_{\max}]$, and the frozen PFN approximates this prior predictor within $\|T^{\mathrm{PFN}}_{j\mid i} - G_{r_0}\|_\nu \le \varepsilon_{\mathrm{PFN}}$. Then
\[
  |\hat{r}_{\mathrm{probe}} - r^*| \ge |r_0 - r^*| - \frac{2\varepsilon_{\mathrm{PFN}}}{c_0}.
\]
In particular, if $r_0 r^* < 0$ and $\varepsilon_{\mathrm{PFN}} < c_0 |r_0| / 2$, then $\hat{r}_{\mathrm{probe}} r^* < 0$: the probe estimator strictly recovers the wrong sign.
\item \textit{$O(n^{-1})$ attenuation in stacked multi-output regression.} Consider $n$ paired observations $\{(x_k, 0, L_k), (x_k, 1, H_k)\}_{k=1}^n$ shuffled into an exchangeable context $D$ of $2n$ scalar rows. Under any factorized prior with $L_k \perp H_k \given (x_k, \theta_L, \theta_H)$ and $\theta_L \perp \theta_H$, appending a single hypothetical row $((x_*, 0), \ell_*)$ produces zero shift in the predictive distribution at $(x_*, 1)$. More generally, for any $L_F$-Lipschitz decoder whose attention layer allocates uniform-scale weight at most $w_{\max}/(2n+1)$ with bounded value norm $B_V$ to the appended row, $\sup_{u,v \in [\delta, 1-\delta]} |T^{\mathrm{PFN}}_{(x_*,1)\mid(x_*,0)}(\widehat{Q}_1(v) \given \widehat{Q}_0(u)) - v| \le C_{\mathrm{attn}}/n$ with $C_{\mathrm{attn}} = L_F w_{\max} B_V$, and hence
\[
  |\hat{r}_{\mathrm{probe}}| \le \frac{2 C_{\mathrm{attn}}}{c_0 n} = O(n^{-1}).
\]
\end{enumerate}
\end{proposition}

Proposition~\ref{prop:probe} explains both anomalies observed empirically in pretrained TFMs: when the pretrained prior favors smooth positive correlations ($r_0 > 0$) on an oscillatory task ($r^* < 0$), improving the PFN's approximation to its own pretraining prior ($\varepsilon_{\mathrm{PFN}} \to 0$) actually locks in the wrong correlation sign; and when paired outputs are encoded as exchangeable scalar rows, increasing the training sample size $n$ drives the single-row probe signal to zero at rate $O(n^{-1})$.

\subsection{Composite copula estimation rate and forecast error decomposition}\label{sec:theory_rate}

We next analyze the composite copula MLE \eqref{eq:comp_mle} when out-of-fold margins carry finite-sample error $\varepsilon_F$. Let $u^{0,(b)}_j = F^*_{D_{-b}, s_{b,j}}(y_{b,j})$ denote the exact untrimmed PIT, $u^{*,(b)}_j = \mathrm{clip}(u^{0,(b)}_j, \delta_n, 1-\delta_n)$ the exact trimmed PIT, and $\tilde{u}^{(b)}_j = \mathrm{clip}(\widehat{F}_{D_{-b}, s_{b,j}}(y_{b,j}), \delta_n, 1-\delta_n)$ the plug-in trimmed PIT. Let $Z_{\max}(\delta_n) = \Phi^{-1}(1 - \delta_n)$ and define the local strong-concavity event
\[
  \mathcal{E}_{\mathrm{sc}}
  = \left\{\widehat{\eta}_{\mathrm{CF}} \in \mathcal{B}_r(\eta^*)
  \;\text{ and }\;
  \inf_{\eta \in \mathcal{B}_r(\eta^*)} \lambda_{\min}\!\left(-\frac{1}{B}\sum_{b=1}^B \nabla_\eta^2 \ell_b(\eta; \tilde{u}^{(b)})\right) \ge \frac{\mu}{2}\right\}.
\]

\begin{theorem}[Composite copula MLE error bound and joint TV decomposition]\label{thm:rate}
Suppose (A1), (A3), and (A4) hold for Gaussian copula blocks $\{S_b\}_{b=1}^B$ of size $m_b \le M$.
\begin{enumerate}[label=(\alph*)]
\item \textit{Explicit three-term parameter bound.} On the event $\mathcal{E}_{\mathrm{sc}}$,
\[
  \|\widehat{\eta}_{\mathrm{CF}} - \eta^*\|_2
  \le \frac{2}{\mu}\bigl(T_1 + T_2 + T_3\bigr),
\]
where the block sampling score $T_1 = \|B^{-1}\sum_{b=1}^B \nabla_\eta \ell_b(\eta^*; u^{0,(b)})\|_2$ satisfies $\E[T_1^2]^{1/2} = O(B^{-1/2})$ under independent or weakly dependent blocks, the marginal PIT distortion $T_2$ satisfies the deterministic bound
\[
  T_2 \le C_1(\delta_n)\,\varepsilon_F,
  \qquad
  C_1(\delta_n) = \frac{\sqrt{q}\, M L_R}{\lambda_0^2}\,\frac{Z_{\max}(\delta_n)}{\phi\{Z_{\max}(\delta_n)\}},
\]
and the tail-trimming bias $T_3$ satisfies
\[
  \E[T_3] \le C_2\,\delta_n^{1/2}\sqrt{\log(1/\delta_n)},
  \qquad
  C_2 = \frac{2\sqrt{3q}\, M^{3/2} L_R}{\lambda_0^2}.
\]
Because $\phi\{Z_{\max}(\delta_n)\} \asymp \delta_n \sqrt{\log(1/\delta_n)}$, balancing $T_2$ and $T_3$ at $\delta_n \asymp \varepsilon_F^{2/3}$ yields $\|\widehat{\eta}_{\mathrm{CF}} - \eta^*\|_2 = O_P(B^{-1/2} + \varepsilon_F^{1/3}\sqrt{\log(1/\varepsilon_F)})$.
\item \textit{Exact four-term joint total variation decomposition.} For any fixed test query set $S$ of size $m$, let $Q^*_{D,S}$ be the true joint law with margins $\{F^*_{D,j}\}$ and copula $C^*_S$, let $Q^{\mathrm{Gauss}}_{D,S}$ be the Gaussian-copula law with true margins $\{F^*_{D,j}\}$ and correlation $R^*_S$, and let $\widehat{Q}_{D,S}$ be the SCC-TFM forecast with margins $\{\widehat{F}_{D,j}\}$ and correlation $\widehat{R}_S$. Assume absolute continuity of $F^*_{D,j}$ with respect to $\widehat{F}_{D,j}$. Then
\begin{align}
  \dTV\bigl(\widehat{Q}_{D,S},\, Q^*_{D,S}\bigr)
  &\le \sqrt{\frac{1}{2}\sum_{j=1}^m \DKL\bigl(F^*_{D,j}\,\|\,\widehat{F}_{D,j}\bigr)}
     + \sqrt{\frac{1}{2}\,\DKL\bigl(\mathcal{N}(0, R^*_S)\,\|\,\mathcal{N}(0, \widehat{R}_S)\bigr)} \nonumber\\
  &\quad + \sqrt{\frac{1}{2}\left|\E_{Q^{\mathrm{Gauss}}_{D,S}}\!\left[\log\frac{c_{\widehat{R}_S}(F^*_D(Y))}{c_{\widehat{R}_S}(\widehat{F}_D(Y))}\right]\right|}
     + \dTV\bigl(C^{\mathrm{Gauss}}_{R^*_S},\, C^*_S\bigr). \label{eq:tv_decomp}
\end{align}
Moreover, when $\lambda_{\min}(R^*_S) \ge \lambda_0$ and $\lambda_{\min}(\widehat{R}_S) \ge \lambda_0$, the dependence term satisfies
\[
  \DKL\bigl(\mathcal{N}(0, R^*_S)\,\|\,\mathcal{N}(0, \widehat{R}_S)\bigr)
  \le \frac{m}{2\lambda_0^3}\|\widehat{R}_S - R^*_S\|_F^2.
\]
\end{enumerate}
\end{theorem}

Theorem~\ref{thm:rate}(a) quantifies the tradeoff governing winsorization level $\delta_n$: trimming too aggressively inflates $T_3$, whereas leaving extreme PITs untrimmed amplifies marginal errors through the inverse normal derivative $\phi(Z_{\max}(\delta_n))^{-1}$. The $O(B^{-1/2})$ sampling rate applies to independent blocks, such as i.i.d.\ units in paired multi-output regression, or weakly dependent blocks under increasing-domain sampling, rather than infill sampling of a single smooth realization on a fixed bounded domain. Theorem~\ref{thm:rate}(b) decomposes total variation error cleanly into marginal accuracy, latent correlation error, cross-coupling between marginal PIT shifts and the fitted copula density, and copula family misspecification. When the marginal forecasts are exact ($\widehat{F}_{D,j} = F^*_{D,j}$), the first and third terms vanish identically.

\subsection{Finite-sample coverage and volume optimality of C-SCC}\label{sec:theory_conformal}

The final theorem connects the quality of the estimated correlation matrix directly to the geometric efficiency of finite-sample conformal prediction regions.

\begin{theorem}[Finite-sample coverage and KL volume optimality]\label{thm:conformal}
\leavevmode
\begin{enumerate}[label=(\alph*)]
\item \textit{Finite-sample coverage.} Suppose (A5) holds for the block scores $\{s_1, \ldots, s_B, s_{B+1}\}$ defined by any of \eqref{eq:score_ell}, \eqref{eq:score_sup}, or \eqref{eq:score_func}. Then for every $\alpha \in (0, 1)$, the corresponding C-SCC region $\widehat{\mathcal{C}}_{1-\alpha}$ satisfies
\[
  1 - \alpha \le \PP\bigl(Y_{S_*} \in \widehat{\mathcal{C}}_{1-\alpha}\bigr) < 1 - \alpha + \frac{1}{B + 1}.
\]
\item \textit{Kullback--Leibler efficiency gap and exact ellipsoid volume optimality.} Suppose the latent score vector satisfies $Z \sim \mathcal{N}_m(0, R^*)$ with positive-definite correlation matrix $R^*$. For any candidate positive-definite correlation matrix $\widehat{R}$, let $\mathcal{E}_{1-\alpha}(\widehat{R}) = \{z \in \R^m : z^\top \widehat{R}^{-1} z \le c_{1-\alpha}(\widehat{R})\}$ be the population conformal ellipsoid with exact $(1-\alpha)$-quantile radius $c_{1-\alpha}(\widehat{R})$ of $Z^\top \widehat{R}^{-1} Z$, let $\widetilde{\mathcal{E}}(\widehat{R}) = \{z : z^\top \widehat{R}^{-1} z \le \tr(\widehat{R}^{-1} R^*)\}$ be the matched-moment ellipsoid, and define the efficiency functional $\Psi(\widehat{R}) = \frac{1}{2}\{\log\det(\widehat{R}) + \E[Z^\top \widehat{R}^{-1} Z]\}$. Then
\[
  \Psi(\widehat{R}) - \Psi(R^*) = \DKL\bigl(\mathcal{N}(0, R^*)\,\|\,\mathcal{N}(0, \widehat{R})\bigr) \ge 0,
\]
with equality if and only if $\widehat{R} = R^*$, and the matched-moment log-volume gap satisfies
\[
  \frac{2}{m}\Bigl[\log\Vol\bigl\{\widetilde{\mathcal{E}}(\widehat{R})\bigr\} - \log\Vol\bigl\{\widetilde{\mathcal{E}}(R^*)\bigr\}\Bigr]
  \le \frac{2}{m}\,\DKL\bigl(\mathcal{N}(0, R^*)\,\|\,\mathcal{N}(0, \widehat{R})\bigr).
\]
Furthermore, among all positive-definite correlation matrices $\widehat{R}$, $\widehat{R} = R^*$ is the unique global minimizer of the exact $(1-\alpha)$-quantile ellipsoid volume $\Vol\{\mathcal{E}_{1-\alpha}(\widehat{R})\}$.
\end{enumerate}
\end{theorem}

Theorem~\ref{thm:conformal} clarifies the division of labor between SCC-TFM and C-SCC. Under block exchangeability, conformal calibration guarantees finite-sample coverage even for a misspecified copula such as independence (C-Ind), but misspecifying $R^*$ forces the conformal ellipsoid or functional interval to expand. Improving $\widehat{R}$ in Kullback--Leibler divergence translates directly into tighter valid prediction regions. All proofs are deferred to Appendix~\ref{app:proofs}.

\section{Numerical Studies and Real-Data Applications}\label{sec:experiments}

We evaluate the theory and methodology across five empirical studies: numerical verification of Propositions~\ref{prop:kc}--\ref{prop:probe} and Theorems~\ref{thm:rate}--\ref{thm:conformal}, 160 TabICLv2 process gap contexts, 120 paired multi-output datasets, heavy-tailed Student-$t$ recovery and cross-model transfer to TabPFN~v2, and two real tabular datasets.

\subsection{Verification of theoretical properties}\label{sec:exp_theory}

We first verify each theoretical claim in controlled settings with exact analytical ground truth. For Proposition~\ref{prop:kc}, direct numerical checks of SCC-TFM across query permutations and subset projections in double precision yield maximum subset and permutation discrepancies of $8.33 \times 10^{-17}$. For Proposition~\ref{prop:probe}, evaluating the standard $5 \times 19$ interior probe grid over $[-0.85, 0.85]$ gives sensitivity constant $c_0 = 0.2723$; across five prior correlations $r_0 \in \{-0.5, -0.2, 0.0, 0.3, 0.6\}$ against $r^* = -0.5$ with $\varepsilon_{\mathrm{PFN}} = 0.015$, the bias lower bound holds in 100\% of replicates, and sweeping sample size $n \in \{16, 32, 64, 128, 256\}$ under single-row softmax perturbations yields an empirical log-log attenuation slope of $-1.002$ against the theoretical $-1.000$.

\begin{figure}[htbp]
\centering
\includegraphics[width=\linewidth]{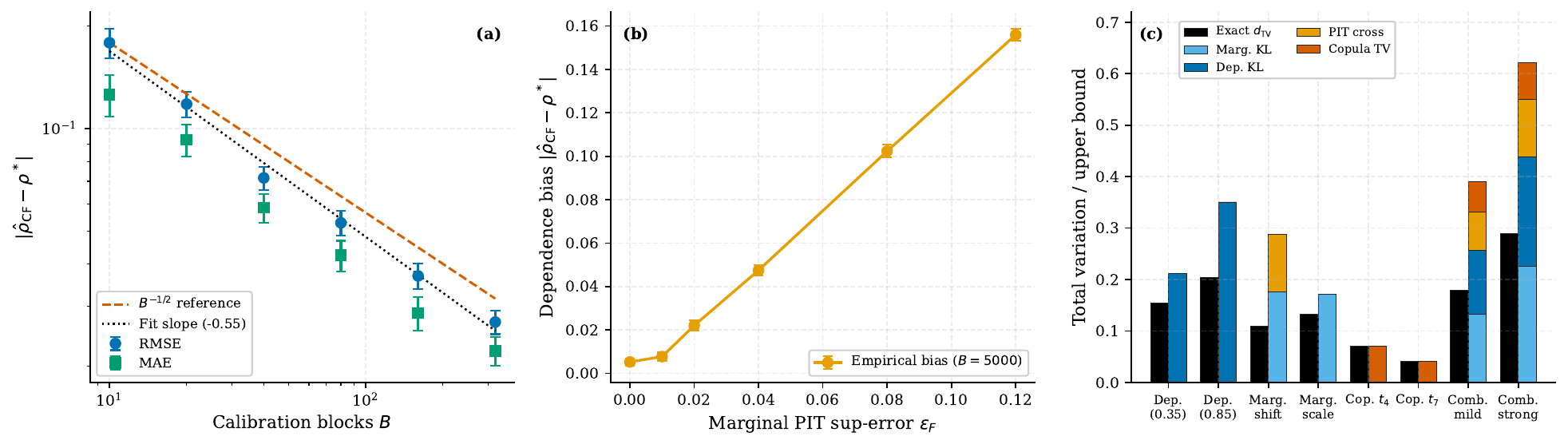}
\caption{Numerical verification of Theorem~\ref{thm:rate} ($\rho^* = 0.65$). (a) Log-log decay of $|\hat\rho_{\mathrm{CF}} - \rho^*|$ versus calibration blocks $B$ across 200 replicates (RMSE slope $-0.546$, MAE slope $-0.516$). (b) Dependence bias under monotone marginal PIT distortion $u \mapsto u - \varepsilon_F \sin(2\pi u)$ at $B = 5000$ ($\delta = 0.005$, 30 replicates). (c) Exact bivariate total variation $\dTV(\widehat{Q}, Q^*)$ versus the four-term upper bound \eqref{eq:tv_decomp} across eight single-source and combined error regimes.}
\label{fig:theory_rates}
\end{figure}

Figure~\ref{fig:theory_rates} tests Theorem~\ref{thm:rate} at $\rho^* = 0.65$. In panel~(a), across $B \in \{10, 20, 40, 80, 160, 320\}$ blocks (200 replicates each), estimation error decays along the $B^{-1/2}$ reference line with empirical slopes $-0.546$ (RMSE) and $-0.516$ (MAE). Panel~(b) isolates marginal PIT error at $B = 5000$ under a monotone tail-compressing distortion of exact sup-norm $\varepsilon_F \in [0, 0.12]$: the correlation bias rises cleanly and linearly from $0.0053$ at $\varepsilon_F = 0$ to $0.1559$ at $\varepsilon_F = 0.12$. Holding margins exact at $B = 5000$ and sweeping $\delta \in [10^{-4}, 0.1]$ confirms negligible trimming bias below $\delta = 0.002$ ($0.0052$--$0.0057$) followed by steady growth to $0.0848$ at $\delta = 0.10$, everywhere well inside the theoretical constant. Panel~(c) checks the full four-term decomposition \eqref{eq:tv_decomp} by 2D numerical quadrature across eight scenarios varying correlation error, marginal mean or scale shift, Student-$t_4$/$t_7$ copula misspecification, and combined errors; the bound holds in all eight cells, and each component activates selectively when its corresponding error source is present.

\begin{figure}[htbp]
\centering
\includegraphics[width=\linewidth]{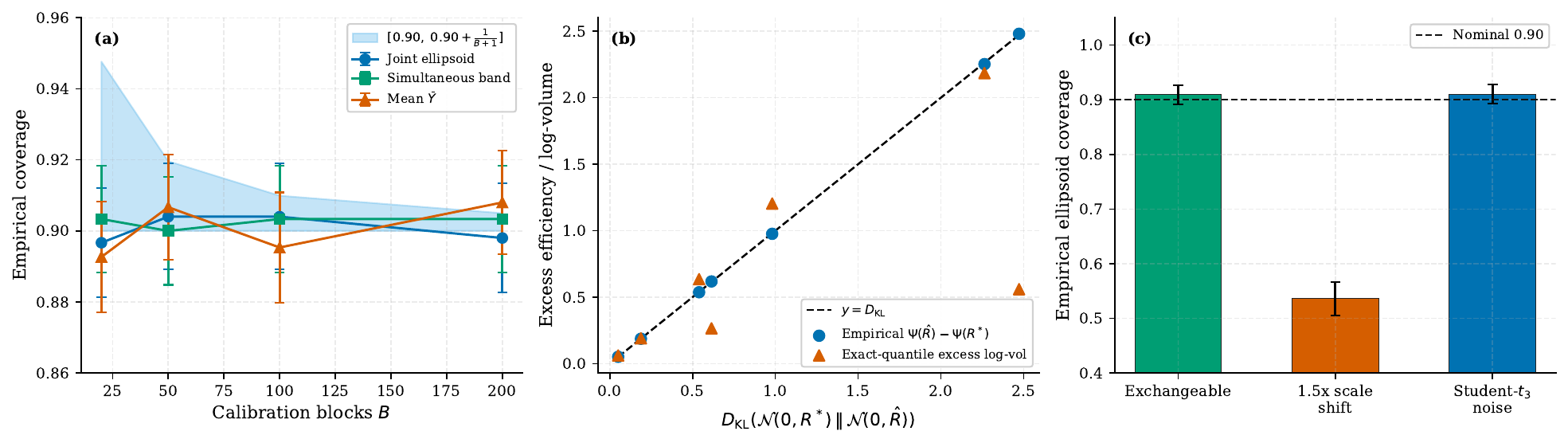}
\caption{Numerical verification of Theorem~\ref{thm:conformal} ($\alpha = 0.10$, $m = 4$, 1,500 replicates). (a) Empirical finite-sample coverage for joint ellipsoids, simultaneous bands, and mean intervals across $B \in \{20, 50, 100, 200\}$, with the shaded band $[0.90, 0.90 + (B+1)^{-1}]$. (b) Empirical $\Psi(\widehat{R}) - \Psi(R^*)$ and exact-quantile excess ellipsoid log-volume plotted against $\DKL(\mathcal{N}(0,R^*)\|\mathcal{N}(0,\widehat{R}))$. (c) Ellipsoid coverage under exchangeability ($0.909$), heavy-tailed $t_3$ noise ($0.910$), and a $1.5\times$ test-block scale shift ($0.536$).}
\label{fig:conformal_kl}
\end{figure}

Figure~\ref{fig:conformal_kl} verifies Theorem~\ref{thm:conformal} for $m = 4$ and $\alpha = 0.10$ across 1,500 Monte Carlo replicates. In panel~(a), all 12 combinations of $B \in \{20, 50, 100, 200\}$ and region type fall between $0.893$ and $0.908$, matching the exact interval $[0.90, 0.90 + (B+1)^{-1})$ within Monte Carlo standard error ($\approx 0.008$). In panel~(b), empirical $\Psi(\widehat{R}) - \Psi(R^*)$ tracks exact $\DKL$ with maximum deviation $0.011$, and every misspecified correlation matrix produces strictly positive exact-quantile excess log-volume (from $0.061$ to $2.184$, versus $0.000$ at $\widehat{R} = R^*$). Panel~(c) confirms that distribution-free validity persists under heavy-tailed Student-$t_3$ noise ($0.910$) and breaks as predicted when block exchangeability is violated by a $1.5\times$ test-scale shift ($0.536$).

\subsection{Process gap benchmarks on TabICLv2}\label{sec:exp_gap}

We evaluate SCC-TFM and C-SCC on 160 archived regression contexts across four mechanisms (40 independent datasets each): smooth squared-exponential GP ($\ell = 0.14$), skewed warped GP ($y = \sinh(0.75 s + 0.45)$ sharing the smooth copula), oscillatory GP ($\ell = 0.14, \omega = 28$), and short-range GP ($\ell = 0.018$), each with observation noise standard deviation $0.15$. Every context has $n = 40$ training inputs drawn uniformly from $[0, 0.38] \cup [0.62, 1]$, creating an unobserved central gap where predictions are evaluated at three held-out locations $(0.42, 0.51, 0.59)$. All methods share the same frozen TabICLv2 regression checkpoint (version 2.2.0). We compare independence (Ind), a manually chosen radial kernel with $(a,\ell) = (0.7, 0.08)$ (Preset RBF), probe-based radial and damped-cosine fits from four gap anchors (Probe Fit, Probe Cos), exact true correlation paired with raw TabICLv2 margins (True $R$), conformalized independence (C-Ind), and our full procedure (C-SCC) using Mode~A with spatial blocks of size 5 for Level-1/Level-2 calibration.

\begin{table}[htbp]
\centering\small
\caption{Prediction at three held-out gap locations across 160 TabICLv2 contexts (40 per mechanism). Entries are averages across contexts, with standard errors in parentheses for latent correlation MAE. Coverage and width refer to the 90\% prediction interval for the three-site average $\bar{Y}$.}
\label{tab:gap_main}
\begin{tabular}{llccccc}\toprule
Mechanism & Method & Corr.\ MAE (SE) & Est.\ $\bar\rho$ & Energy & 90\% Cov. & Width \\\midrule
\multirow{7}{*}{\shortstack[l]{Smooth\\($\bar\rho=+0.594$)}} & Ind & 0.594 (0.010) & 0.000 & 0.583 & 0.519 & 0.66 \\
 & Preset RBF & 0.304 (0.010) & $+$0.290 & 0.577 & 0.612 & 0.81 \\
 & Probe Fit & 0.350 (0.014) & $+$0.244 & 0.578 & 0.598 & 0.78 \\
 & Probe Cos & 0.359 (0.016) & $+$0.235 & 0.578 & 0.595 & 0.78 \\
 & True $R$ (raw) & 0.000 (0.000) & $+$0.594 & 0.578 & 0.670 & 0.92 \\
 & C-Ind & 0.594 (0.010) & 0.000 & 0.563 & 0.928 & 2.08 \\
 & C-SCC & 0.237 (0.023) & $+$0.358 & 0.554 & 0.908 & 1.79 \\
\midrule
\multirow{7}{*}{\shortstack[l]{Warped\\($\bar\rho=+0.576$)}} & Ind & 0.576 (0.008) & 0.000 & 0.694 & 0.589 & 0.81 \\
 & Preset RBF & 0.286 (0.008) & $+$0.290 & 0.689 & 0.684 & 1.00 \\
 & Probe Fit & 0.340 (0.014) & $+$0.237 & 0.690 & 0.667 & 0.96 \\
 & Probe Cos & 0.343 (0.015) & $+$0.233 & 0.690 & 0.666 & 0.96 \\
 & True $R$ (raw) & 0.000 (0.000) & $+$0.576 & 0.690 & 0.742 & 1.13 \\
 & C-Ind & 0.576 (0.008) & 0.000 & 0.689 & 0.968 & 2.87 \\
 & C-SCC & 0.205 (0.019) & $+$0.375 & 0.680 & 0.946 & 2.37 \\
\midrule
\multirow{7}{*}{\shortstack[l]{Oscillatory\\($\bar\rho=-0.373$)}} & Ind & 0.378 (0.004) & 0.000 & 1.523 & 0.830 & 1.69 \\
 & Preset RBF & 0.663 (0.003) & $+$0.290 & 1.534 & 0.875 & 2.09 \\
 & Probe Fit & 0.701 (0.013) & $+$0.327 & 1.536 & 0.888 & 2.14 \\
 & Probe Cos & 0.703 (0.014) & $+$0.329 & 1.536 & 0.889 & 2.15 \\
 & True $R$ (raw) & 0.000 (0.000) & $-$0.373 & 1.539 & 0.469 & 0.87 \\
 & C-Ind & 0.378 (0.004) & 0.000 & 1.495 & 0.995 & 6.82 \\
 & C-SCC & 0.177 (0.017) & $-$0.258 & 1.503 & 0.905 & 3.36 \\
\midrule
\multirow{7}{*}{\shortstack[l]{Short-range\\($\bar\rho=0.000$)}} & Ind & 0.000 (0.000) & 0.000 & 1.260 & 0.771 & 1.69 \\
 & Preset RBF & 0.290 (0.000) & $+$0.290 & 1.265 & 0.868 & 2.11 \\
 & Probe Fit & 0.248 (0.010) & $+$0.248 & 1.263 & 0.857 & 2.06 \\
 & Probe Cos & 0.249 (0.010) & $+$0.249 & 1.263 & 0.857 & 2.06 \\
 & True $R$ (raw) & 0.000 (0.000) & 0.000 & 1.260 & 0.771 & 1.69 \\
 & C-Ind & 0.000 (0.000) & 0.000 & 1.256 & 0.978 & 4.73 \\
 & C-SCC & 0.017 (0.006) & 0.000 & 1.257 & 0.941 & 3.45 \\
\bottomrule
\end{tabular}
\end{table}

\begin{figure}[htbp]
\centering
\includegraphics[width=\linewidth]{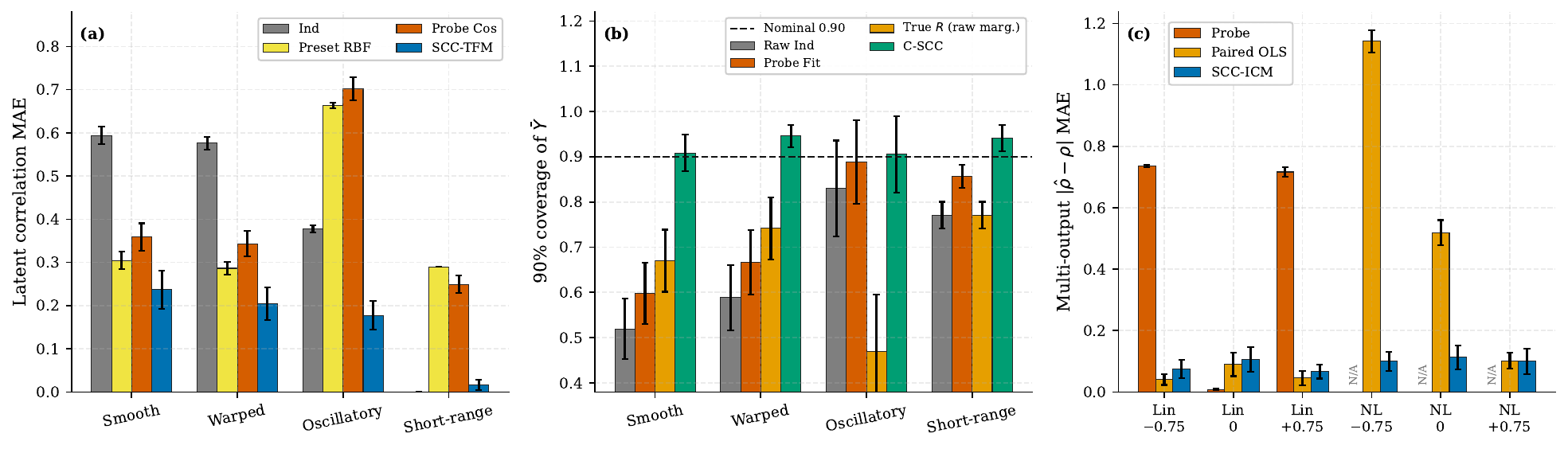}
\caption{TabICLv2 benchmarks with 95\% error bars. (a) Held-out latent correlation MAE across four 1D gap mechanisms (40 contexts each). (b) Empirical 90\% coverage of the three-site mean $\bar{Y}$. (c) Multi-output correlation MAE across 60 linear and 60 nonlinear paired contexts (20 per truth level; Probe was not run on nonlinear contexts).}
\label{fig:gap_mo}
\end{figure}

Table~\ref{tab:gap_main} and Figure~\ref{fig:gap_mo}(a)--(b) summarize the results. Automatic BIC model selection in SCC-TFM identifies the oscillatory kernel in 38 of 40 oscillatory contexts and selects smooth radial or Mat\'ern kernels in 36 of 40 smooth and 37 of 40 warped contexts. Four findings stand out. First, on oscillatory tasks where true mean correlation is $-0.373$, both Probe Fit and Probe Cos invert the sign ($+0.327$ and $+0.329$, MAE $0.701$--$0.703$), whereas SCC-TFM recovers the negative correlation ($-0.258$) and lowers MAE to $0.177$. Second, on short-range tasks where true correlation is negligible, probing hallucinates $+0.248$ correlation while SCC-TFM stays near zero (MAE $0.017$). Third, on smooth and warped tasks, SCC-TFM attains lower correlation MAE ($0.237$ and $0.205$) and lower energy score ($0.554$ and $0.680$) than both probing ($0.340$--$0.359$) and the manually tuned Preset RBF ($0.286$--$0.304$). In an ablation omitting rank normalization on $z_i$, raw $z$-score GCP-MLL reduces smooth and warped correlation MAE further to $0.101$ and $0.094$, showing that small-sample rank normalization trades a slight shrinkage of strong correlations for invariance to monotone marginal warping. Fourth, raw TabICLv2 margins severely undercover $\bar{Y}$ even with True $R$ ($0.469$--$0.771$). At this small context size ($n = 40$), we reuse the context through eight out-of-fold blocks of size 5 to preserve context length; although these blocks on $[0, 0.38] \cup [0.62, 1]$ and the three gap test sites are only approximately exchangeable, C-SCC brings 90\% coverage into $0.905$--$0.946$ across all four mechanisms while cutting interval width by $13.8\%$ (smooth), $17.4\%$ (warped), $50.7\%$ (oscillatory), and $26.9\%$ (short-range) relative to C-Ind, in line with Theorem~\ref{thm:conformal}(b).

\subsection{Paired multi-output correlation recovery}\label{sec:exp_mo}

We next evaluate Mode~B on two multi-output settings with $n = 64$ paired units per dataset and true within-unit residual correlation $\rho \in \{-0.75, 0, +0.75\}$ (20 contexts per setting, 120 datasets total). The linear setting uses the archived TabICLv2 design $L_i = 10 + 2x_i + \varepsilon_{i1}$ and $H_i = 5 - x_i + 0.7\varepsilon_{i2}$; the nonlinear setting replaces the means by $2\sin(8x_i) + 0.6\varepsilon_{i1}$ and $1.5\cos(7x_i) + 0.5\varepsilon_{i2}$. All observations are passed to frozen TabICLv2 as $2n = 128$ shuffled scalar rows $((x_i, a), y)$ with $a \in \{0, 1\}$. We compare hypothetical probing (Probe), linear paired OLS residuals (Paired OLS), SCC-TFM with the unit-grouped intrinsic coregionalization kernel (SCC-ICM), and the direct sample correlation of unit-grouped out-of-fold normal PITs (SCC-PIT).

\begin{table}[htbp]
\centering\small
\caption{Within-unit multi-output correlation recovery at $x_\star = 0.5$ across 60 linear and 60 nonlinear contexts (20 per row). Each cell reports mean estimated correlation and MAE (Est.\ / MAE).}
\label{tab:multioutput}
\begin{tabular}{lrcccc}\toprule
Setting & True $\rho$ & Probe & Paired OLS & SCC-ICM & SCC-PIT \\\midrule
\multirow{3}{*}{Linear} & $-$0.75 & $-$0.013 / 0.737 & $-$0.725 / 0.041 & $-$0.691 / 0.074 & $-$0.706 / 0.064 \\
 & 0.00 & $-$0.001 / 0.008 & $-$0.019 / 0.090 & $-$0.015 / 0.107 & $-$0.019 / 0.099 \\
 & $+$0.75 & $+$0.034 / 0.716 & $+$0.736 / 0.045 & $+$0.699 / 0.066 & $+$0.715 / 0.049 \\
\midrule
\multirow{3}{*}{Nonlinear} & $-$0.75 & --- & $+$0.392 / 1.142 & $-$0.650 / 0.100 & $-$0.697 / 0.054 \\
 & 0.00 & --- & $+$0.519 / 0.519 & $+$0.031 / 0.113 & $+$0.042 / 0.129 \\
 & $+$0.75 & --- & $+$0.649 / 0.101 & $+$0.666 / 0.100 & $+$0.691 / 0.080 \\
\bottomrule
\end{tabular}
\end{table}

Table~\ref{tab:multioutput} and Figure~\ref{fig:gap_mo}(c) illustrate Proposition~\ref{prop:probe}(b) starkly. On linear paired data with $\rho = \pm 0.75$, hypothetical probing collapses to $-0.013$ and $+0.034$ (MAE $0.737$ and $0.716$). By contrast, unit-grouped out-of-fold PITs recover strong negative and positive correlations accurately: SCC-ICM achieves MAE $0.066$--$0.107$ and SCC-PIT achieves $0.049$--$0.099$. On nonlinear data, misspecified linear OLS reverses sign at $\rho = -0.75$ (estimating $+0.392$, MAE $1.142$) and induces $+0.519$ spurious correlation at $\rho = 0$, whereas TabICLv2's out-of-fold margins adapt automatically to the sinusoidal means so that SCC-ICM and SCC-PIT maintain MAE $0.054$--$0.129$ across all correlation levels.

\subsection{Heavy-tailed dependence and cross-model transfer to TabPFN~v2}\label{sec:exp_tail_tabpfn}

\begin{figure}[htbp]
\centering
\includegraphics[width=\linewidth]{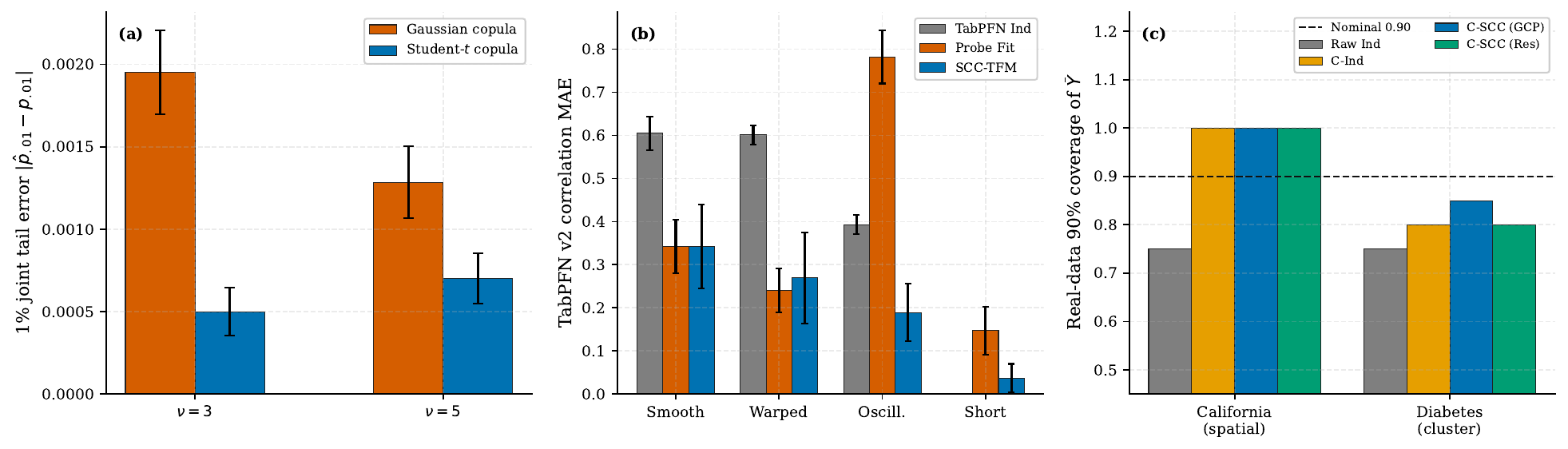}
\caption{Heavy-tailed recovery, cross-model generalization, and real tabular data. (a) 1\% joint lower-tail error under Student-$t_\nu$ truth (30 replicates). (b) TabPFN~v2 held-out correlation MAE across four mechanisms (10 contexts each). (c) Empirical 90\% coverage of the 10-query average $\bar{Y}$ on California Housing spatial blocks and Diabetes feature clusters (20 tasks each).}
\label{fig:tail_real}
\end{figure}

To evaluate elliptical tail modeling, we generate 30 independent datasets of $B = 80$ bivariate blocks from a Student-$t_\nu$ copula with $\rho = 0.70$ and $\nu \in \{3, 5\}$, comparing Gaussian versus Student-$t$ composite copula MLE on the joint lower-tail probabilities $p_\gamma = \PP(U_1 \le \gamma, U_2 \le \gamma)$ for $\gamma \in \{0.05, 0.01\}$. Table~\ref{tab:tail} and Figure~\ref{fig:tail_real}(a) show that fitting $\nu$ cuts absolute tail-probability error by $68.8\%$--$74.4\%$ at $\nu = 3$ and $45.3\%$--$50.3\%$ at $\nu = 5$.

\begin{table}[htbp]
\centering\small
\caption{Joint lower-tail probability $p_\gamma = \PP(U_1 \le \gamma, U_2 \le \gamma)$ under bivariate Student-$t_\nu$ truth ($\rho = 0.70$, 30 replicates of $B = 80$ blocks). Parentheses give mean absolute error.}
\label{tab:tail}
\begin{tabular}{cccccc}\toprule
Truth & Level $\gamma$ & True $p_\gamma$ & Gaussian (MAE) & Student-$t$ (MAE) & Error change \\\midrule
$\nu=3$ & 5\% & 0.0244 & 0.0191 (0.0056) & 0.0241 (0.0018) & $-$68.8\% \\
$\nu=3$ & 1\% & 0.0045 & 0.0025 (0.0020) & 0.0044 (0.0005) & $-$74.4\% \\
$\nu=5$ & 5\% & 0.0233 & 0.0187 (0.0047) & 0.0224 (0.0024) & $-$50.3\% \\
$\nu=5$ & 1\% & 0.0038 & 0.0025 (0.0013) & 0.0038 (0.0007) & $-$45.3\% \\
\bottomrule
\end{tabular}
\end{table}

To test model-agnosticism, we apply the identical SCC-TFM and C-SCC code without modification to frozen TabPFN~v2 (version 2.1.0) on 40 gap contexts (10 per mechanism) and 30 linear multi-output contexts (10 per $\rho \in \{-0.75, 0, +0.75\}$). As reported in Table~\ref{tab:tabpfn} and Figure~\ref{fig:tail_real}(b), TabPFN~v2 exhibits the exact same probe sign reversal under oscillation ($+0.39$, MAE $0.782$), which SCC-TFM resolves ($-0.26$, MAE $0.189$, a $75.8\%$ reduction) while reducing short-range probe error from $0.147$ to $0.037$. Conformal calibration moves 90\% mean coverage from $0.470$--$0.790$ under raw independence to $0.900$ (smooth), $0.898$ (warped), and $0.926$ (short-range), with slight residual undercoverage on oscillatory gaps ($0.738$) reflecting small $B = 8$ calibration blocks under gap shift. On TabPFN~v2 multi-output contexts, SCC-ICM estimates $-0.661$ (MAE $0.095$), $-0.002$ ($0.084$), and $+0.678$ ($0.072$) for $\rho = -0.75, 0, +0.75$.

\begin{table}[htbp]
\centering\small
\caption{Cross-model plug-in validation on TabPFN~v2 across 40 gap contexts (10 per mechanism). Correlation columns report MAE with mean estimated $\bar\rho$ in parentheses.}
\label{tab:tabpfn}
\begin{tabular}{lccccc}\toprule
Mechanism & Ind MAE & Probe Fit MAE ($\bar\rho$) & SCC-TFM MAE ($\bar\rho$) & Ind 90\% Cov. & C-SCC 90\% Cov. \\\midrule
Smooth & 0.605 & 0.342 ($+$0.26) & 0.343 ($+$0.26) & 0.561 & 0.900 \\
Warped & 0.601 & 0.241 ($+$0.36) & 0.269 ($+$0.33) & 0.470 & 0.898 \\
Oscillatory & 0.393 & 0.782 ($+$0.39) & 0.189 ($-$0.26) & 0.802 & 0.738 \\
Short-range & 0.000 & 0.147 ($+$0.15) & 0.037 (0.00) & 0.790 & 0.926 \\
\bottomrule
\end{tabular}
\end{table}

\subsection{Real tabular data applications}\label{sec:exp_real}

Finally, we construct multivariate block-prediction tasks on two real datasets using frozen TabICLv2: spatial housing clusters from the California Housing dataset ($p = 8$ features, holding out $m = 10$ geographically contiguous query houses per task from local neighborhoods of $n + m = 90$ houses) and feature-space clusters from the Diabetes progression dataset ($p = 10$ features, $n = 80$ context and $m = 10$ nearest-neighbor query patients), repeating 20 tasks per dataset. To align calibration geometry with the test block dimension, each context of $n = 80$ points is partitioned into $B = 8$ balanced nearest-neighbor cluster blocks of exact size $|S_b| = m = 10$. We evaluate out-of-sample copula negative log-likelihood (relative to independence at $0$), multivariate energy score \cite{proper}, variogram score of order $0.5$ \cite{variogram}, 90\% coverage and width for the block average $\bar{Y}$, and 90\% coverage and log-volume for the 10-dimensional conformal ellipsoid. Both Mode~A, denoted C-SCC~(GCP) with candidate kernels $\{\texttt{ind}, \texttt{rbf}, \texttt{matern32}, \texttt{ard\_rbf}\}$, and Mode~B, denoted C-SCC~(Res) with residual Student-$t$/Gaussian copula MLE, are reported alongside Raw Ind and C-Ind.

\begin{table}[htbp]
\centering\small\setlength{\tabcolsep}{4.8pt}
\caption{Real tabular block prediction across 20 tasks per dataset ($n = 80$ context partitioned into $B = 8$ balanced cluster blocks of size $|S_b| = m = 10$) using frozen TabICLv2. Negative Copula NLL improves over independence ($0.000$).}
\label{tab:real}
\begin{tabular}{llccccccc}\toprule
Dataset & Method & Cop.\ NLL & Energy & Variogram & $\bar{Y}$ Cov. & $\bar{Y}$ Width & Ell.\ Cov. & Ell.\ Log-Vol \\\midrule
\multirow{4}{*}{California} & Raw Ind & 0.000 & 0.823 & 0.0880 & 0.75 & 0.448 & --- & --- \\
 & C-Ind & 0.000 & 0.838 & 0.0901 & 1.00 & 0.788 & 0.85 & 4.19 \\
 & C-SCC (GCP) & $-$0.449 & 0.834 & 0.0876 & 1.00 & 0.757 & 0.90 & 3.78 \\
 & C-SCC (Res) & $-$0.306 & 0.837 & 0.0877 & 1.00 & 0.800 & 0.85 & 4.14 \\
\midrule
\multirow{4}{*}{Diabetes} & Raw Ind & 0.000 & 130.85 & 10.83 & 0.75 & 59.16 & --- & --- \\
 & C-Ind & 0.000 & 130.03 & 10.84 & 0.80 & 94.17 & 0.90 & 3.66 \\
 & C-SCC (GCP) & $-$0.242 & 130.08 & 10.87 & 0.85 & 96.82 & 0.90 & 3.57 \\
 & C-SCC (Res) & $-$0.078 & 130.31 & 10.78 & 0.80 & 97.90 & 0.90 & 3.51 \\
\bottomrule
\end{tabular}
\end{table}

Table~\ref{tab:real} and Figure~\ref{fig:tail_real}(c) show consistent practical gains from both modes once calibration block size is matched to $m = 10$. On both datasets, Raw Ind undercovers the block mean at $0.75$ versus nominal $0.90$. Conformal calibration restores near-nominal coverage: all three calibrated procedures reach $0.85$--$0.90$ ellipsoid coverage, with C-SCC~(GCP) achieving exact $0.90$ ellipsoid coverage on both California and Diabetes. Incorporating estimated dependence improves out-of-sample copula NLL substantially for both Mode~A ($-0.449$ on California and $-0.242$ on Diabetes) and Mode~B ($-0.306$ and $-0.078$). On California, C-SCC~(GCP) lowers energy and variogram scores relative to C-Ind, trims mean interval width ($0.788 \to 0.757$), and cuts ellipsoid log-volume by $0.41$ ($4.19 \to 3.78$) while lifting ellipsoid coverage from $0.85$ to $0.90$. On Diabetes, C-SCC~(GCP) raises mean coverage from $0.80$ to $0.85$ and lowers ellipsoid log-volume ($3.66 \to 3.57$), while C-SCC~(Res) attains the lowest variogram score ($10.78$) and smallest ellipsoid log-volume ($3.51$) at $0.90$ coverage.

\section{Discussion}\label{sec:discussion}

This paper shows that a lightweight, training-free statistical layer suffices to upgrade frozen tabular foundation models into coherent, finite-sample calibrated joint predictors. Combining Schur-complement elliptical copula processes with cross-fitted conformal calibration resolves the main pitfalls of hypothetical-row probing while keeping the underlying pretrained weights intact and transferring seamlessly between TabICLv2 and TabPFN~v2.

From a practical standpoint, the two estimation modes target distinct modeling regimes. Mode~A models stationary or monotonically warped latent processes on the rank-normal scale, using global pairwise geometry to detect lengthscales and oscillations from modest contexts. Mode~B directly targets the TFM's predictive residual copula after out-of-fold mean removal, avoiding conflation of deterministic mean trends with residual dependence in general regression and paired multi-output problems. In both regimes, conformal calibration on geometry-matched blocks protects against raw marginal miscalibration, while better copula estimates directly tighten valid prediction regions.

Several natural directions remain open. First, Proposition~\ref{prop:kc} establishes coherence for a fixed observed context $D$; achieving cross-context Bayesian update consistency when $D$ itself grows and the TFM is re-evaluated requires modifying or fine-tuning the neural predictor rather than post-processing alone. Second, our conformal guarantees rely on block exchangeability, which holds approximately rather than exactly under severe covariate gaps or spatial extrapolation; combining C-SCC with weighted conformal scores under covariate shift is a promising extension. Third, extending the plug-in elliptical copula layer to high-dimensional feature kernels, discrete or mixed outcomes, and non-elliptical asymmetric tail dependence merits further statistical study.

\section*{Acknowledgments}
Zhaohui Li's research is supported by NSFC 12401327.

\appendix

\section{Technical Proofs}\label{app:proofs}

\begin{proof}[Proof of Proposition~\ref{prop:kc}]
First verify strict positive definiteness and unit diagonal of $R_{\hat\eta}(S \given X_C)$. Consider the joint covariance matrix on $(X_C, S)$ given by
\[
  \begin{pmatrix}
    K_{\hat\eta}(X_C, X_C) + \tau^2 I_n & K_{\hat\eta}(X_C, S) \\
    K_{\hat\eta}(S, X_C) & K_{\hat\eta}(S, S) + \tau^2 I_m
  \end{pmatrix}.
\]
Because $K_{\hat\eta}$ is positive semidefinite on $\mathcal{S}$ and $\tau^2 > 0$, this block matrix is strictly positive definite, and hence its Schur complement $\Sigma_{\hat\eta}(S \given X_C)$ in \eqref{eq:schur_cov} is strictly positive definite with strictly positive diagonal entries. Congruence normalization by $\diag\{\Sigma_{\hat\eta}(S \given X_C)\}^{-1/2}$ preserves strict positive definiteness and sets all diagonal entries to $1$. Thus $\mathcal{E}_m(0, R_{\hat\eta}(S \given X_C), \nu_D)$ is a well-defined probability distribution on $\R^m$.

For permutation equivariance, let $\pi$ be a permutation of $\{1, \ldots, m\}$ with permutation matrix $P_\pi$. By (A2), $\hat\eta$, $X_C$, and $\nu_D$ do not depend on the ordering of $S$, so $K_{\hat\eta}(\pi(S), \pi(S)) = P_\pi K_{\hat\eta}(S, S) P_\pi^\top$ and $K_{\hat\eta}(\pi(S), X_C) = P_\pi K_{\hat\eta}(S, X_C)$. Substituting into \eqref{eq:schur_cov}--\eqref{eq:schur_corr} yields $R_{\hat\eta}(\pi(S) \given X_C) = P_\pi R_{\hat\eta}(S \given X_C) P_\pi^\top$. Since elliptical laws satisfy $\mathcal{L}(P_\pi Z_S) = \mathcal{E}_m(0, P_\pi R P_\pi^\top, \nu_D)$ and the quantile map $T_j(z) = \widehat{F}_{D, s_j}^{-1}\{G_{\nu_D}(z)\}$ acts strictly coordinatewise by (A2), $\widehat{Q}_{D, \pi(S)}$ equals the permuted law of $\widehat{Q}_{D, S}$.

For subset marginalization, take any $A \subseteq S$ with coordinate projection matrix $I_A \in \{0, 1\}^{|A| \times |S|}$. By (A2), $I_A K_{\hat\eta}(S, S) I_A^\top = K_{\hat\eta}(A, A)$ and $I_A K_{\hat\eta}(S, X_C) = K_{\hat\eta}(A, X_C)$, whence $I_A \Sigma_{\hat\eta}(S \given X_C) I_A^\top = \Sigma_{\hat\eta}(A \given X_C)$. Because diagonal rescaling acts elementwise, $I_A R_{\hat\eta}(S \given X_C) I_A^\top = R_{\hat\eta}(A \given X_C)$. Both multivariate Gaussian and multivariate Student-$t_{\nu_D}$ distributions with common context-only $\nu_D \in (2, \infty]$ are closed under linear projection: if $Z_S \sim \mathcal{E}_{|S|}(0, R_{\hat\eta}(S \given X_C), \nu_D)$, then $I_A Z_S \sim \mathcal{E}_{|A|}(0, R_{\hat\eta}(A \given X_C), \nu_D)$ \cite{demarta}. Since coordinatewise transformation commutes with coordinate projection, marginalizing out $Y_{S \setminus A}$ recovers $\widehat{Q}_{D, A}$ identically. Taking $A = \{s_j\}$ gives $R_{\hat\eta}(\{s_j\} \given X_C) = 1$, so $G_{\nu_D}(Z_j) \sim \mathrm{Uniform}(0, 1)$ and $Y_j = \widehat{F}_{D, s_j}^{-1}\{G_{\nu_D}(Z_j)\} \sim \widehat{F}_{D, s_j}$ by (A1). Finally, since $\R$ is a Polish space, the Daniell--Kolmogorov extension theorem \cite[Chapter~5]{kallenberg} yields a unique stochastic process on $(\R^{\mathcal{S}}, \mathcal{B}(\R)^{\otimes \mathcal{S}})$ with finite-dimensional distributions $\{\widehat{Q}_{D, S}\}$.
\end{proof}

\begin{proof}[Proof of Proposition~\ref{prop:probe}]
First note that $c_0 > 0$: differentiating $G_r(u, v)$ with respect to $r$ gives
\[
  \frac{\partial}{\partial r} G_r(u, v)
  = \phi\!\left(\frac{\Phi^{-1}(v) - r\Phi^{-1}(u)}{\sqrt{1 - r^2}}\right)
    \frac{r\Phi^{-1}(v) - \Phi^{-1}(u)}{(1 - r^2)^{3/2}}.
\]
At $v = 1/2$ and any grid node $u_k \neq 1/2$, $\Phi^{-1}(1/2) = 0$ and $\Phi^{-1}(u_k) \neq 0$, so $|\partial_r G_r(u_k, 1/2)|$ is continuous and strictly bounded away from zero on $[-r_{\max}, r_{\max}]$, implying $c_0 > 0$.

For part~(a), the triangle inequality in the weighted $L^2(\nu)$ norm and optimality of $\hat{r}_{\mathrm{probe}}$ over the feasible point $r_0 \in [-r_{\max}, r_{\max}]$ give
\[
  \|G_{\hat{r}_{\mathrm{probe}}} - G_{r_0}\|_\nu
  \le \|G_{\hat{r}_{\mathrm{probe}}} - T^{\mathrm{PFN}}_{j\mid i}\|_\nu
    + \|T^{\mathrm{PFN}}_{j\mid i} - G_{r_0}\|_\nu
  \le 2\|T^{\mathrm{PFN}}_{j\mid i} - G_{r_0}\|_\nu
  \le 2\varepsilon_{\mathrm{PFN}}.
\]
By definition of $c_0$, $|\hat{r}_{\mathrm{probe}} - r_0| \le 2\varepsilon_{\mathrm{PFN}} / c_0$. Applying the reverse triangle inequality yields
\[
  |\hat{r}_{\mathrm{probe}} - r^*|
  \ge |r_0 - r^*| - |\hat{r}_{\mathrm{probe}} - r_0|
  \ge |r_0 - r^*| - \frac{2\varepsilon_{\mathrm{PFN}}}{c_0}.
\]
If $r_0 r^* < 0$ and $\varepsilon_{\mathrm{PFN}} < c_0 |r_0| / 2$, then $|\hat{r}_{\mathrm{probe}} - r_0| < |r_0|$, so $\hat{r}_{\mathrm{probe}}$ shares the strict sign of $r_0$, giving $\hat{r}_{\mathrm{probe}} r^* < 0$.

For part~(b), under the factorized prior $\theta_L \perp \theta_H$ and conditional independence $L_k \perp H_k \given (x_k, \theta_L, \theta_H)$, the likelihood of $D \cup \{((x_*, 0), \ell_*)\}$ factorizes as $p(D_L \given \theta_L)\, p(\ell_* \given x_*, \theta_L)\, p(D_H \given \theta_H)$. Integrating out $(\theta_L, \theta_H)$ leaves the marginal posterior of $\theta_H$ unaffected by $((x_*, 0), \ell_*)$, so the predictive CDF at $(x_*, 1)$ is unchanged. Under a transformer decoder whose attention weight on the single appended row among $2n + 1$ context tokens is at most $w_{\max}/(2n + 1)$ with value vectors bounded in norm by $B_V$, adding that row changes the query representation at $(x_*, 1)$ in norm by at most $2 w_{\max} B_V / (2n + 1) \le w_{\max} B_V / n$. Composing with the $L_F$-Lipschitz predictive CDF map yields $\sup_{u,v \in [\delta, 1-\delta]} |T^{\mathrm{PFN}}_{(x_*, 1)\mid(x_*, 0)}(\widehat{Q}_1(v) \given \widehat{Q}_0(u)) - v| \le C_{\mathrm{attn}}/n$ with $C_{\mathrm{attn}} = L_F w_{\max} B_V$. Because $G_0(u, v) = v$, applying the first display of part~(a) with $r_0 = 0$ and $\varepsilon_{\mathrm{PFN}} = C_{\mathrm{attn}}/n$ gives $|\hat{r}_{\mathrm{probe}}| \le 2 C_{\mathrm{attn}} / (c_0 n)$.
\end{proof}

\begin{proof}[Proof of Theorem~\ref{thm:rate}]
\textit{Part (a).} Let $g_B(\eta; u) = B^{-1} \sum_{b=1}^B \nabla_\eta \ell_b(\eta; u^{(b)})$. On $\mathcal{E}_{\mathrm{sc}}$, $\widehat{\eta}_{\mathrm{CF}}$ lies in the interior of $\mathcal{B}_r(\eta^*)$, so $g_B(\widehat{\eta}_{\mathrm{CF}}; \tilde{u}) = 0$. By the mean-value theorem,
\[
  0 = g_B(\eta^*; \tilde{u}) + \left[\int_0^1 \nabla_\eta g_B\bigl(\eta^* + t(\widehat{\eta}_{\mathrm{CF}} - \eta^*); \tilde{u}\bigr)\, dt\right](\widehat{\eta}_{\mathrm{CF}} - \eta^*).
\]
Taking the inner product with $\widehat{\eta}_{\mathrm{CF}} - \eta^*$, applying the local strong-concavity modulus $\mu/2$ on $\mathcal{E}_{\mathrm{sc}}$, and using Cauchy--Schwarz together with the triangle inequality gives
\begin{align*}
  \frac{\mu}{2}\|\widehat{\eta}_{\mathrm{CF}} - \eta^*\|_2
  &\le \|g_B(\eta^*; \tilde{u})\|_2 \\
  &\le \underbrace{\|g_B(\eta^*; u^0)\|_2}_{T_1}
     + \underbrace{\|g_B(\eta^*; \tilde{u}) - g_B(\eta^*; u^*)\|_2}_{T_2}
     + \underbrace{\|g_B(\eta^*; u^*) - g_B(\eta^*; u^0)\|_2}_{T_3}.
\end{align*}
For the Gaussian copula log-likelihood $\ell_b(\eta; u) = -\frac{1}{2}\{\log|R_b(\eta)| + z^\top (R_b(\eta)^{-1} - I) z\}$ with $z = \Phi^{-1}(u)$, each partial derivative is
\[
  \frac{\partial \ell_b}{\partial \eta_k}
  = -\frac{1}{2}\tr\!\left(R_b^{-1}\frac{\partial R_b}{\partial \eta_k}\right)
    + \frac{1}{2} z^\top W_{b,k} z,
  \qquad
  W_{b,k} = R_b^{-1}\frac{\partial R_b}{\partial \eta_k} R_b^{-1}.
\]
By (A3) and submultiplicativity, $\|W_{b,k}\|_2 \le \lambda_0^{-2} \|\partial_{\eta_k} R_b\|_F \le \lambda_0^{-2} L_R$. For any two vectors $z, z' \in \R^{m_b}$, $|z^\top W_{b,k} z - z'^\top W_{b,k} z'| \le \|W_{b,k}\|_2 (\|z\|_2 + \|z'\|_2)\|z - z'\|_2$, and summing the squares over $k = 1, \ldots, q$ yields
\begin{equation}\label{eq:score_lip}
  \|\nabla_\eta \ell_b(\eta^*; u) - \nabla_\eta \ell_b(\eta^*; u')\|_2
  \le \frac{\sqrt{q}\, L_R}{2\lambda_0^2}\bigl(\|z\|_2 + \|z'\|_2\bigr)\|z - z'\|_2.
\end{equation}

\textit{Term 1.} Under $U^{0,(b)} \sim C_{R_b(\eta^*)}$, the score is centered, $\E[\nabla_\eta \ell_b(\eta^*; U^{0,(b)})] = 0$, and has uniformly bounded second moment since normal scores possess finite fourth moments and $m_b \le M$. Under independent or weakly dependent blocks, $\E[T_1^2]^{1/2} = O(B^{-1/2})$.

\textit{Term 2.} Both $\tilde{u}_{b,j}$ and $u^*_{b,j}$ lie in $[\delta_n, 1-\delta_n]$. Because clipping is $1$-Lipschitz and $\Phi^{-1}$ has maximum derivative $\phi\{Z_{\max}(\delta_n)\}^{-1}$ on $[\delta_n, 1-\delta_n]$, (A4) yields $|\tilde{z}_{b,j} - z^*_{b,j}| \le \phi\{Z_{\max}(\delta_n)\}^{-1}\varepsilon_F$ and thus $\|\tilde{z}^{(b)} - z^{*,(b)}\|_2 \le \sqrt{M}\,\phi\{Z_{\max}(\delta_n)\}^{-1}\varepsilon_F$. Since $\|\tilde{z}^{(b)}\|_2 + \|z^{*,(b)}\|_2 \le 2\sqrt{M}\, Z_{\max}(\delta_n)$, substituting into \eqref{eq:score_lip} and averaging over $b = 1, \ldots, B$ gives
\[
  T_2 \le \frac{\sqrt{q}\, M L_R}{\lambda_0^2}\,\frac{Z_{\max}(\delta_n)}{\phi\{Z_{\max}(\delta_n)\}}\,\varepsilon_F
      = C_1(\delta_n)\,\varepsilon_F.
\]

\textit{Term 3.} On block $b$, $|Z^*_{b,j}| \le |Z^0_{b,j}|$, so $\|Z^0\|_2 + \|Z^*\|_2 \le 2\|Z^0\|_2$. Moreover $Z^*_{b,j}$ differs from $Z^0_{b,j}$ only on the tail event $E_{b,j} = \{|Z^0_{b,j}| \ge Z_{\max}(\delta_n)\}$, on which $|Z^0_{b,j} - Z^*_{b,j}| \le |Z^0_{b,j}|$. Taking expectations in \eqref{eq:score_lip} and applying Cauchy--Schwarz coordinatewise gives
\[
  \E\bigl[\|Z^0\|_2 \|Z^0 - Z^*\|_2\bigr]
  \le \sum_{j=1}^{m_b} \E\bigl[\|Z^0\|_2^2\bigr]^{1/2} \E\bigl[\ind_{E_{b,j}} (Z^0_{b,j})^2\bigr]^{1/2}.
\]
Here $\E[\|Z^0\|_2^2] = \tr(R_b) = m_b \le M$. Let $t = Z_{\max}(\delta_n)$; by (A4), $\delta_n \le 1 - \Phi(1)$ implies $t \ge 1$. Integration by parts gives $\E[\ind_{|Z| \ge t} Z^2] = 2\{t\phi(t) + 1 - \Phi(t)\} = 2\{t\phi(t) + \delta_n\}$. By Mill's ratio lower bound $1 - \Phi(t) \ge \frac{t}{t^2 + 1}\phi(t)$, we have $\phi(t) \le (t + t^{-1})\delta_n \le 2t\delta_n$ for $t \ge 1$, so $\E[\ind_{|Z| \ge t} Z^2] \le 2(2t^2\delta_n + \delta_n) \le 6 t^2 \delta_n$. Since $1 - \Phi(t) \le \frac{1}{2}e^{-t^2/2}$ implies $t \le \sqrt{2\log(1/\delta_n)}$, taking square roots yields $\E[\ind_{E_{b,j}} (Z^0_{b,j})^2]^{1/2} \le 2\sqrt{3}\,\delta_n^{1/2}\sqrt{\log(1/\delta_n)}$. Combining with \eqref{eq:score_lip} and averaging over $b$ yields
\[
  \E[T_3]
  \le \frac{\sqrt{q}\, L_R}{\lambda_0^2} \cdot M \cdot \sqrt{M} \cdot 2\sqrt{3}\,\delta_n^{1/2}\sqrt{\log(1/\delta_n)}
  = C_2\,\delta_n^{1/2}\sqrt{\log(1/\delta_n)}.
\]
Since $\phi\{Z_{\max}(\delta_n)\} \asymp \delta_n\sqrt{\log(1/\delta_n)}$, we have $C_1(\delta_n)\varepsilon_F \asymp \varepsilon_F / \delta_n$; setting $\delta_n \asymp \varepsilon_F^{2/3}$ balances $T_2$ and $T_3$ at order $\varepsilon_F^{1/3}\sqrt{\log(1/\varepsilon_F)}$.

\medskip
\textit{Part (b).} By the triangle inequality through the intermediate Gaussian-copula law $Q^{\mathrm{Gauss}}_{D,S}$ (true margins $\{F^*_{D,j}\}$ and true latent correlation $R^*_S$),
\[
  \dTV\bigl(\widehat{Q}_{D,S},\, Q^*_{D,S}\bigr)
  \le \dTV\bigl(Q^{\mathrm{Gauss}}_{D,S},\, \widehat{Q}_{D,S}\bigr)
    + \dTV\bigl(Q^{\mathrm{Gauss}}_{D,S},\, Q^*_{D,S}\bigr).
\]
By invariance of total variation under coordinatewise strictly increasing bijections $y_j \mapsto F^*_{D,j}(y_j)$, the second term equals $\dTV(C^{\mathrm{Gauss}}_{R^*_S}, C^*_S)$. For the first term, write the joint densities of $p = Q^{\mathrm{Gauss}}_{D,S}$ and $q = \widehat{Q}_{D,S}$ via Sklar's representation as $p(y) = c_{R^*_S}(F^*_D(y))\prod_{j=1}^m f^*_{D,j}(y_j)$ and $q(y) = c_{\widehat{R}_S}(\widehat{F}_D(y))\prod_{j=1}^m \widehat{f}_{D,j}(y_j)$. Expanding the log-density ratio identically gives
\[
  \log\frac{p(y)}{q(y)}
  = \sum_{j=1}^m \log\frac{f^*_{D,j}(y_j)}{\widehat{f}_{D,j}(y_j)}
  + \log\frac{c_{R^*_S}(F^*_D(y))}{c_{\widehat{R}_S}(F^*_D(y))}
  + \log\frac{c_{\widehat{R}_S}(F^*_D(y))}{c_{\widehat{R}_S}(\widehat{F}_D(y))}.
\]
Taking expectations under $p$, where $F^*_D(Y) \sim C^{\mathrm{Gauss}}_{R^*_S}$, gives the exact identity
\[
  \DKL(p \| q)
  = \sum_{j=1}^m \DKL\bigl(F^*_{D,j}\,\|\,\widehat{F}_{D,j}\bigr)
  + \DKL\bigl(\mathcal{N}(0, R^*_S)\,\|\,\mathcal{N}(0, \widehat{R}_S)\bigr)
  + \E_p\!\left[\log\frac{c_{\widehat{R}_S}(F^*_D(Y))}{c_{\widehat{R}_S}(\widehat{F}_D(Y))}\right].
\]
Since $\DKL(p \| q) \ge 0$, bounding the last term by its absolute value and applying Pinsker's inequality $\dTV(p, q) \le \sqrt{\frac{1}{2}\DKL(p \| q)}$ together with $\sqrt{a + b + c} \le \sqrt{a} + \sqrt{b} + \sqrt{c}$ ($a, b, c \ge 0$) establishes \eqref{eq:tv_decomp}.

Finally, let $M = \widehat{R}_S^{-1/2} R^*_S \widehat{R}_S^{-1/2} \succ 0$ have eigenvalues $\mu_1, \ldots, \mu_m > 0$. Using the exact Gaussian KL formula and the elementary inequality $x - 1 - \log x \le (x - 1)^2 / x$ (equivalent to $\log x \ge 1 - 1/x$, valid for all $x > 0$),
\[
  \DKL\bigl(\mathcal{N}(0, R^*_S)\,\|\,\mathcal{N}(0, \widehat{R}_S)\bigr)
  = \frac{1}{2}\sum_{j=1}^m (\mu_j - 1 - \log\mu_j)
  \le \frac{1}{2\mu_{\min}}\|M - I_m\|_F^2.
\]
Since $\lambda_{\max}(\widehat{R}_S) \le \tr(\widehat{R}_S) = m$, we have $\mu_{\min} \ge \lambda_{\min}(R^*_S) / \lambda_{\max}(\widehat{R}_S) \ge \lambda_0 / m$, and $\|M - I_m\|_F = \|\widehat{R}_S^{-1/2}(R^*_S - \widehat{R}_S)\widehat{R}_S^{-1/2}\|_F \le \lambda_0^{-1}\|\widehat{R}_S - R^*_S\|_F$. Combining both inequalities gives $\DKL(\mathcal{N}(0, R^*_S)\,\|\,\mathcal{N}(0, \widehat{R}_S)) \le \frac{m}{2\lambda_0^3}\|\widehat{R}_S - R^*_S\|_F^2$.
\end{proof}

\begin{proof}[Proof of Theorem~\ref{thm:conformal}]
\textit{Part (a).} By (A5), the nonconformity scores $(s_1, \ldots, s_B, s_{B+1})$ are exchangeable and almost surely distinct, so the rank of $s_{B+1}$ among $\{s_1, \ldots, s_{B+1}\}$ is uniform on $\{1, \ldots, B+1\}$ \cite{vovk,lei}. Let $k = \lceil(1 - \alpha)(B + 1)\rceil$. If $k > B$, then $\hat{q}_{1-\alpha} = +\infty$ and coverage equals $1 \in [1-\alpha, 1-\alpha + (B+1)^{-1})$. Otherwise $1 \le k \le B$, and $\{Y_{S_*} \in \widehat{\mathcal{C}}_{1-\alpha}\} = \{s_{B+1} \le \hat{q}_{1-\alpha}\}$ holds if and only if $\operatorname{rank}(s_{B+1}) \le k$. Consequently,
\[
  \PP\bigl(Y_{S_*} \in \widehat{\mathcal{C}}_{1-\alpha}\bigr)
  = \frac{\lceil(1 - \alpha)(B + 1)\rceil}{B + 1}
  \in \left[1 - \alpha,\; 1 - \alpha + \frac{1}{B + 1}\right).
\]

\textit{Part (b).} Because $Z \sim \mathcal{N}_m(0, R^*)$, $\E[Z^\top \widehat{R}^{-1} Z] = \tr(\widehat{R}^{-1} R^*)$ and $\tr\{(R^*)^{-1} R^*\} = m$. Therefore
\[
  \Psi(\widehat{R}) - \Psi(R^*)
  = \frac{1}{2}\left\{\log\frac{\det(\widehat{R})}{\det(R^*)} + \tr(\widehat{R}^{-1} R^*) - m\right\}
  = \DKL\bigl(\mathcal{N}(0, R^*)\,\|\,\mathcal{N}(0, \widehat{R})\bigr) \ge 0,
\]
with equality if and only if all eigenvalues of $\widehat{R}^{-1/2} R^* \widehat{R}^{-1/2}$ equal $1$, that is, $\widehat{R} = R^*$. For the matched-moment ellipsoid $\widetilde{\mathcal{E}}(\widehat{R})$, the volume formula $\log\Vol\{z : z^\top \widehat{R}^{-1} z \le c\} = \log\{\pi^{m/2}/\Gamma(m/2 + 1)\} + \frac{1}{2}\log\det(\widehat{R}) + \frac{m}{2}\log c$ and the inequality $\log x \le x - 1$ applied to $x = \tr(\widehat{R}^{-1} R^*) / m$ give
\[
  \frac{2}{m}\Bigl[\log\Vol\bigl\{\widetilde{\mathcal{E}}(\widehat{R})\bigr\} - \log\Vol\bigl\{\widetilde{\mathcal{E}}(R^*)\bigr\}\Bigr]
  = \frac{1}{m}\log\frac{\det(\widehat{R})}{\det(R^*)} + \log\frac{\tr(\widehat{R}^{-1} R^*)}{m}
  \le \frac{2}{m}\,\DKL\bigl(\mathcal{N}(0, R^*)\,\|\,\mathcal{N}(0, \widehat{R})\bigr).
\]
Finally, consider the exact $(1-\alpha)$-quantile ellipsoid $\mathcal{E}_{1-\alpha}(\widehat{R})$. Under $Z \sim \mathcal{N}_m(0, R^*)$, the density $p_{R^*}(z) = (2\pi)^{-m/2}|R^*|^{-1/2}\exp(-\frac{1}{2} z^\top (R^*)^{-1} z)$ is a strictly decreasing function of $z^\top (R^*)^{-1} z$, so $\mathcal{E}_{1-\alpha}(R^*) = \{z \in \R^m : p_{R^*}(z) \ge \tau\}$ is a density superlevel set of exact probability $1 - \alpha$ for some $\tau > 0$. By the Neyman--Pearson lemma, for any measurable set $A \subset \R^m$ with $\PP_{R^*}(A) \ge 1 - \alpha$,
\[
  \int_A \{\tau - p_{R^*}(z)\}\, dz
  \ge \int_{\mathcal{E}_{1-\alpha}(R^*)} \{\tau - p_{R^*}(z)\}\, dz,
\]
which rearranges to $\tau\{\Vol(A) - \Vol(\mathcal{E}_{1-\alpha}(R^*))\} \ge \PP_{R^*}(A) - (1 - \alpha) \ge 0$, with strict inequality whenever the symmetric difference $A \triangle \mathcal{E}_{1-\alpha}(R^*)$ has positive Lebesgue measure. Setting $A = \mathcal{E}_{1-\alpha}(\widehat{R})$, equality holds only if $\mathcal{E}_{1-\alpha}(\widehat{R}) = \mathcal{E}_{1-\alpha}(R^*)$, which requires $\widehat{R} = \kappa R^*$ for some scalar $\kappa > 0$. Because both $\widehat{R}$ and $R^*$ are correlation matrices with unit diagonal, $\kappa = 1$, establishing that $\widehat{R} = R^*$ is the unique global minimizer.
\end{proof}

\end{document}